\documentclass[11pt,a4paper]{article}
\usepackage[T1]{fontenc}
\usepackage[utf8]{inputenc}
\usepackage{amsmath,amssymb,amsthm}
\usepackage[margin=1in]{geometry}
\usepackage{booktabs}
\usepackage{graphicx}
\usepackage[hidelinks]{hyperref}
\hypersetup{pdftitle={Sharp stability constants of the weighted mean equation on an interval},pdfauthor={Adam Y. Shavit}}

\newtheorem{theorem}{Theorem}
\newtheorem{lemma}[theorem]{Lemma}
\newtheorem{proposition}[theorem]{Proposition}
\newtheorem{conjecture}[theorem]{Conjecture}
\theoremstyle{definition}
\newtheorem{definition}[theorem]{Definition}
\theoremstyle{remark}
\newtheorem*{remark}{Remark}

\newcommand{\Def}{\mathrm{D}}
\newcommand{\E}{\mathrm{E}}

\title{\bfseries Sharp stability constants of the weighted mean equation on an interval}

\author{%
  Adam Y. Shavit\thanks{The author has no conflicts
  of interest to disclose. Correspondence: Adam Y. Shavit, Hunter College and the Graduate Center,
  City University of New York, New York, NY, United States. Email: \texttt{as1127@hunter.cuny.edu}.}\\
  Hunter College, City University of New York\\
  The Graduate Center, City University of New York\\
  ORCID \href{https://orcid.org/0009-0008-1235-0995}{0009-0008-1235-0995}%
}
\date{}

\begin{document}
\maketitle

\begin{abstract}
\noindent
In a symmetric loudness match, a listener sets one tone, played to both ears, to sound as loud as two tones
split between the ears. Suppose the listener's loudness scale averages each match with a fixed ear weight $\eta$. Then a
candidate scale that misses every match by at most $\varepsilon$ lies within $C(\eta)\,\varepsilon$ of some straight-line
function of the listener's scale. The smallest such factor $C(\eta)$ is the stability constant of the weighted mean equation
on a bounded interval, the range of levels an experiment presents. We compute it exactly at three unequal ear weights,
for bounded scales (jumps allowed) and for continuous ones alike. At $\eta = \tfrac14$ it is $\tfrac{87242}{65455} \approx 1.33285$.
The upper bound follows from five explicit chains of at most eight steps, each step one use of the defining inequality, and the
lower bound from an explicit function made of straight pieces checked in exact computer arithmetic, so the proof is
computer-assisted. Both bounds turn on one cycle of eight points (a periodic orbit), which gives the denominator
$65455 = 4^8 - 3^4$. With computer-checked steps, the method gives $\tfrac{15}{14}$ at $\eta = \tfrac13$ and
$\tfrac{254269730}{244126801} \approx 1.04155$ at $\tfrac25$. We also prove that the bounded and the
continuous constants agree at every weight from $1 - 1/\sqrt2 \approx 0.293$ to $1/\sqrt2$. A table adds exact, computer-assisted values at
$\tfrac37$, $\tfrac49$, $\tfrac5{11}$ and $\tfrac6{13}$, among them a 26-digit fraction at $\tfrac49$ that a continuous
function attains. We prove that at every weight other than $\tfrac12$ the constant exceeds $1$, so equal ear weights
give the tightest guarantee. Near $\tfrac12$ the excess over $1$ is at most a fixed multiple of the squared distance to $\tfrac12$. The exact
value at $\tfrac15$ is left open. Finally, we state when the constant applies to measured
matches.
\end{abstract}

\section{The question}

A listener hears a tone of level $x$ in the left ear and one of level $u$ in the right, and adjusts a single level,
played to both ears, until the two presentations sound equally loud. Luce \cite{luce2004} called these symmetric
matches. In one branch of his theory, a loudness scale $\psi$ averages each match with a fixed weight $\eta$, the
left ear's share of binaural loudness (his Equation~41). No candidate scale averages real matches exactly. Decibels,
a fitted power function and a loudness model each miss by some amount $\varepsilon$, and a researcher who sees a
small $\varepsilon$ wants to conclude that the candidate lies close to the listener's own scale. That conclusion
needs a factor $C(\eta)$ such that every candidate missing by at most $\varepsilon$ lies within $C(\eta)\,\varepsilon$
of some straight-line function of $\psi$. The smallest such factor is a stability constant, written $C_b$ in
\eqref{eq:constant} below, and we compute it here on a bounded range of levels, the range an experiment presents. At
$\eta = \tfrac14$, the weight of a strongly dominant right ear, the factor is $\tfrac{87242}{65455}$, about $1.333$.
A scale that misses every possible match in the range, not only the measured ones, by at most $0.5$~dB can then lie up to about $0.666$~dB from the nearest straight-line
function of the listener's scale. At every asymmetric weight the factor exceeds $1$, so equal ears give the tightest
guarantee. Section~\ref{sec:applied} states the translation from $\varepsilon$ to distance, proved in
Appendix~\ref{app:translation}, and the assumptions under which it applies to finitely many noisy matches. Luce's correction of 2008 \cite{luce2008} reports that his
program's loudness data reject the case that Equation~41 requires, an additive combination of the ears with a
constant ratio, and concludes that Condition~2 of the correction, a p-additive combination, must hold instead. We
therefore answer the stability question for the weighted-mean branch that the theory states, not for the listeners
those experiments tested. The mathematical sections write $t$ for the weight $\eta$.

\begin{figure}[t]
\centering
\includegraphics[width=\linewidth]{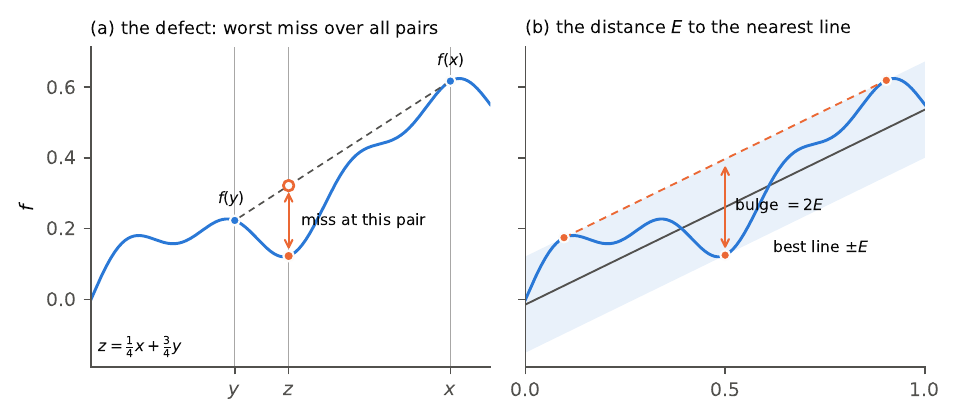}
\caption{\textbf{The defect and the distance to the nearest line.} Left: for one pair of points $x$ and $y$, the open
circle is the weighted average $\tfrac14 f(x) + \tfrac34 f(y)$, placed above the weighted mean
$z = \tfrac14 x + \tfrac34 y$, and the filled circle is $f(z)$. The arrow is the miss at this pair, about $0.20$. The
defect $\Def_{1/4}(f)$ is the largest miss over all pairs, about $0.21$. Right: the nearest line in the uniform
sense (gray) and the narrowest band around it that holds the whole graph, of half-width $\E(f) \approx 0.136$. The
chord through the two outer orange points passes the middle one at a vertical distance equal to $2\E(f)$ to within
$10^{-6}$. By Lemma~\ref{lem:three}, $2\E(f)$ is the largest such distance over all triples. The function is illustrative, $f(x) = 0.55x + 0.1\sin 3\pi x + 0.05\sin 7\pi x$. Its
ratio $\E(f)/\Def_{1/4}(f) \approx 0.66$ lies below the constant $C_b(\tfrac14) \approx 1.33$, as it must.}
\label{fig:defect}
\end{figure}

The researcher's question is a stability question. Hyers \cite{hyers1941} showed that a map which nearly satisfies Cauchy's equation lies uniformly
near an exact solution. Results of this kind are \emph{Hyers--Ulam stability} theorems, and the
\emph{stability constant} is the best factor converting the size of the violation into a distance.
For weighted means on an interval the question reads as follows. Fix a weight $t \in (0,1)$. For a
bounded real function $f$ on $[0,1]$, write its \emph{defect} as
\begin{equation}\label{eq:defect}
\Def_t(f) = \sup_{x,y \in [0,1]} \bigl| f\bigl(tx + (1-t)y\bigr) - t f(x) - (1-t) f(y) \bigr| ,
\end{equation}
the largest amount by which $f$ misses the weighted-mean equation. The exact solutions, the
functions with zero defect among bounded ones, are the affine maps $a(x) = \alpha + \beta x$
(Proposition~\ref{prop:zero}, at every weight). Write
\[
\E(f) = \inf_{\alpha,\beta \in \mathbb{R}} \sup_{x \in [0,1]} |f(x) - \alpha - \beta x|
\]
for the uniform distance from $f$ to the nearest affine map: the largest pointwise error of the best
line, not a least-squares fit. The stability constant is
\begin{equation}\label{eq:constant}
C_b(t) = \sup \Bigl\{ \frac{\E(f)}{\Def_t(f)} : f \text{ bounded on } [0,1],\ \Def_t(f) > 0 \Bigr\},
\end{equation}
so every bounded $f$ lies within $C_b(t)\,\Def_t(f)$ of an affine map, and no smaller factor holds.
Write $C_{\mathrm{cont}}(t)$ for the same supremum over continuous $f$. Exchanging $x$ and $y$ in
\eqref{eq:defect} shows $C_b(t) = C_b(1-t)$, so the weights $t$ and $1-t$ pose one problem.
Figure~\ref{fig:defect} draws the defect and the distance for one function. Read its horizontal axis as the
listener's loudness, rescaled to the interval $[0,1]$, and $f$ as a candidate scale.

The symmetric weight $t = \tfrac12$ is the Jensen equation, whose stability on intervals was settled
by Boros, Páles and Volkmann \cite{borospalesvolkmann2000}. For a fixed weight $t$, Páles \cite{pales2000} (Corollary~2, p.~202, taken with two points and the
constant weights $t$ and $1-t$, and applied to $f$ and to $-f$) passes, on an open interval, from a fixed-weight
defect to an all-weights defect (the same supremum taken over every weight in $(0,1)$ as well as over
$x$ and $y$) at the cost of a factor $1/\min(t,1-t)$; Házy and Páles \cite{hazypales2005} (Theorem~A) restate it and extend it
to defects growing like $|x-y|^p$. The same bound holds on the closed interval $[0,1]$ for bounded $f$, by his
argument (Lemma~\ref{lem:closed}, Appendix~\ref{app:zero}). The step is needed: the open interval leaves out the
pairs with an endpoint, and those pairs carry all of the defect of the indicator of $(0,1)$ (equal to $1$ inside and $0$ at both endpoints). With the Corollary of
Nikodem and Wąsowicz \cite{nikodemwasowicz1995} (p.~163), stated on any interval, which halves an
all-weights defect into a distance to an affine map, this yields an upper bound on $C_b(t)$, not its
exact value: at $t = \tfrac14$ the route gives $\tfrac12 \cdot 4 = 2$.
Dilworth, Howard and Roberts \cite{dhr2006} built,
for any set of weights containing a non-trivial one, the largest bounded one-sided \emph{almost convex}
function vanishing at the endpoints (one-sided: it may fall below its weighted means by any amount but rise above them by at most $1$; Appendix~\ref{sec:lower} writes the class out), and computed it explicitly when the weights are equal. They also proved it lower semicontinuous (their Theorem~2.4 and, by a second proof, Proposition~2.6). For a single unequal weight their
construction exists but no explicit value is given. Molnár and Páles \cite{molnarpales2025} start from the
midpoint defect and bound the defect at every rational weight by a Takagi-type series, which
reduces to a finite sum because the doubling sequence $2^k\lambda$ is eventually periodic modulo~1
(their Proposition~2.7). Periodic orbits enter there through the weight; here they enter through
the point, under four affine maps at one fixed weight. Nefedov \cite{nefedov2026} proves a doubling-orbit
inequality (Lemma~3 there) by iterating a point map, at the midpoint weight on integer grids, until the iterates reach
an endpoint or run along a finite periodic orbit. Our searches of zbMATH Open, arXiv and the
web, including a search for the fraction itself, found no exact value of $C_b(t)$ for any $t \neq \tfrac12$.

\begin{theorem}\label{thm:main}
$C_b(\tfrac14) = C_{\mathrm{cont}}(\tfrac14) = \dfrac{87242}{65455} = 1.3328546\ldots$
\end{theorem}

Section~\ref{sec:results} states each result in words and names the appendix that proves it.
Section~\ref{sec:applied} reads the constant as a tolerance for loudness data, and Section~\ref{sec:scope} states
what the note leaves open. The appendices hold every proof, lemma and computer certificate.

This note belongs to a project on the guarantees behind Luce's matching designs. Two companion manuscripts, both
unpublished \cite{shavitluce,shavittractable}, ask which stability theorem covers each design. Symmetric matching
makes the combination rule return a level unchanged when the level is matched with itself. That property puts the
rule on the boundary that the 1998 square-symmetric stability theorem of Páles, Volkmann and Luce \cite{pvl1998}
excludes. Those manuscripts reach the weighted mean by a different route, on Luce's unbounded scale range, and leave
the bounded range open. Here we compute the bounded-range constant exactly at fixed weights.

\section{The results in words}\label{sec:results}

Each result below is stated once, in words, with the appendix that proves it.

\paragraph{The weight one quarter.} At $t = \tfrac14$ the stability constant is exactly $\tfrac{87242}{65455}$, about
$1.333$, for bounded functions (any candidate with a finite spread of values, jumps allowed) and for continuous
functions alike (Theorem~\ref{thm:main}). The proof has an upper half and a
lower half. The upper half shows that no function has a larger ratio of distance to defect. Subtracting a straight line, rescaling and dividing by the defect reduce every function to one that is zero at
both ends of the interval and has defect at most $1$. For such a function, fixing one of the two averaged points at
an end turns the defect bound into a recursion: the value at one point is at most $1$ plus a fixed fraction of the
value at the next point. Five chains of at most eight
such steps cover every point (Appendices~\ref{sec:quotient} and~\ref{sec:upper}). The lower half exhibits one
function with exactly that ratio. The function is continuous and made of straight pieces, fixed by its values at 875 points. An exact
computer check confirms that its defect is $1$. Its peak height is twice the constant, and its distance to the
nearest line equals the constant (Appendix~\ref{sec:lower}).

\begin{figure}[t]
\centering
\includegraphics[width=\linewidth]{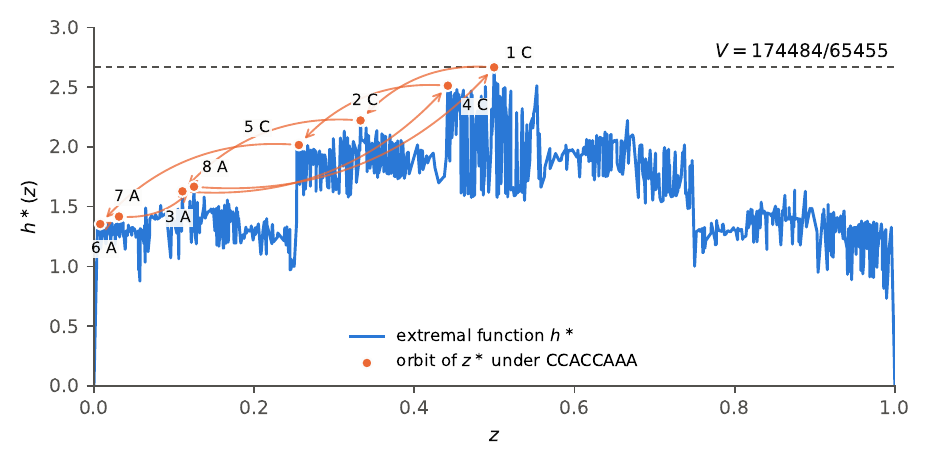}
\caption{\textbf{One cycle of eight points fixes the height of the extremal function.} The blue
curve is the witness $h^\ast$ of Appendix~\ref{sec:lower}; its maximum $V$ (dashed) sits at $z^\ast$,
point~1. Each orange point is labelled with its place in the cycle and the policy applied there,
and each arrow is one step of that policy. At every point the defect inequality holds with
equality, so each value on the cycle is exactly as large as the next one permits. The jagged shape
away from the cycle is a by-product of the linear program that found $h^\ast$. The witness is
continuous everywhere; near $z = 0$, $\tfrac14$, $\tfrac34$ and $1$ it is so steep (a change of
about $1.3$ within $0.005$ at the ends, about $0.9$ within $0.003$ near $\tfrac34$) that at this
scale it looks like a jump. The defect bound
constrains every value, but only the values on the cycle fix the height.}
\label{fig:orbit}
\end{figure}

\paragraph{The origin of the number.} The two halves meet on one cycle of eight points (Figure~\ref{fig:orbit}).
Along the cycle each step of the recursion holds with equality, so the function of the lower half is as tall there as
the recursion permits. Four steps of the cycle keep three quarters of the next value and four keep one quarter. One
trip around the cycle therefore keeps the fraction $3^4/4^8$. The denominator of the constant is $4^8 - 3^4 = 65455$,
and the amounts added along the trip give the numerator (Appendix~\ref{sec:orbit}).

\paragraph{The weights one third and two fifths.} At $t = \tfrac13$ the constant is $\tfrac{15}{14}$, about $1.071$,
for bounded and for continuous functions (Appendix~\ref{sec:third}). The cycle there has two points, and the explicit
function is fixed by its values at 11 points. At $t = \tfrac25$ the constant is $\tfrac{254269730}{244126801}$, about $1.0415$, again for
both classes (Theorem~\ref{thm:twofifths}, Appendix~\ref{sec:twofifths}). Two of the jumps of the bounded function in the proof occur at the points $z = \tfrac25$ and $z = \tfrac35$, the dips, where one step of the recursion reaches an
end of the interval. A continuous function can instead climb out of each of those two points along a steep straight ramp. With
ramps of slope $183$ the climb costs no height, so continuity costs nothing at this weight
(Appendix~\ref{app:ramp}).

\begin{figure}[t]
\centering
\includegraphics[width=\linewidth]{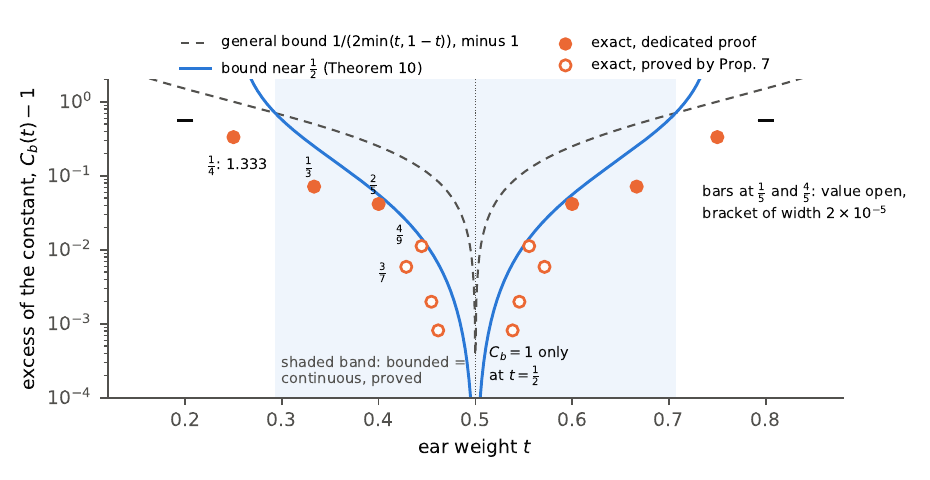}
\caption{\textbf{The constant at every weight the note settles.} The vertical axis is the excess $C_b(t) - 1$ on a
log scale, so $10^{-2}$ means a guarantee $1\%$ looser than at equal weights. All points use exact computer checks.
Filled points use the dedicated proofs at $\tfrac14$, $\tfrac13$, $\tfrac25$ and their mirror weights; open points, the template rows of
Table~\ref{tab:family}, use Proposition~\ref{prop:template}. Black bars bracket the bounded constant at $\tfrac15$ and $\tfrac45$, whose value is open. The
dashed curve is the general bound $1/(2\min(t,1-t))$ of Lemma~\ref{lem:closed}, less $1$, and the blue curve, drawn on $(\tfrac14, \tfrac34)$, is the
bound of Theorem~\ref{thm:cbone}, less $1$, which shrinks with the squared distance to $\tfrac12$. Every
point lies below each curve drawn over it. In the shaded band, from $1 - 1/\sqrt2$ to $1/\sqrt2$,
Proposition~\ref{prop:interval} proves that continuous functions give the same constant. At $t = \tfrac12$ the
constant is exactly $1$, which the log scale cannot show.}
\label{fig:family}
\end{figure}

\paragraph{A family of weights.} Table~\ref{tab:family} gives the constant at the weights $\tfrac13$, $\tfrac25$,
$\tfrac37$, $\tfrac49$, $\tfrac5{11}$ and $\tfrac6{13}$, which approach $\tfrac12$. The rows from $\tfrac37$ on rest
on one template proposition and on exact computer checks by separately written programs. The caption of
Table~\ref{tab:family} lists which checks are duplicated (Appendix~\ref{sec:family}). At $\tfrac49$ the constant is a fraction whose numerator and denominator have 26 digits
each, about $1.0112$. From $\tfrac14$ to $\tfrac6{13}$ the excess of the constant over $1$ shrinks by a factor of about
$400$ (Figure~\ref{fig:family}). The shrinking is not steady: the excess is larger at $\tfrac49$ than at $\tfrac37$.

\begin{table}[t]
\centering
\small
\setlength{\tabcolsep}{4pt}
\begin{tabular}{@{}rllll@{}}
\toprule
$t$ & $C_b(t)$ & & extremal object & status \\
\midrule
$1/4$ & $87242/65455$ & $1.3328546$ & cycle CCACCAAA & Theorem~\ref{thm:main}; $C_{\mathrm{cont}}$ equal \\
$1/3$ & $15/14$ & $1.0714286$ & cycle CA & Appendix~\ref{sec:third}; $C_{\mathrm{cont}}$ equal \\
$2/5$ & $254269730/244126801$ & $1.0415478$ & cycle CACAAABDADAA & Theorem~\ref{thm:twofifths}; $C_{\mathrm{cont}}$ equal \\
$3/7$ & $4613/4586$ & $1.0058875$ & cycle CAAA & template; $C_{\mathrm{cont}}$ equal \\
$4/9$ & see Appendix~\ref{sec:family} & $1.0112237$ & BDD, then a 27-step cycle & template; $C_{\mathrm{cont}}$ equal \\
$5/11$ & $315227/314602$ & $1.0019866$ & cycle CAAAD & template; $C_{\mathrm{cont}}$ equal \\
$6/13$ & $4776265/4772377$ & $1.0008147$ & cycle CAAAAD & template; $C_{\mathrm{cont}}$ equal \\
\bottomrule
\end{tabular}
\caption{The constant at the weights $k/(2k+1)$, $k = 1, \dots, 6$, with the weight $\tfrac14$ for comparison;
$C_b(1-t) = C_b(t)$. The extremal object is the play that attains the peak $V = 2C_b(t)$, written from the extremal
point. ``$C_{\mathrm{cont}}$ equal'' means $C_{\mathrm{cont}}(t) = C_b(t)$ is proved. The rows $\tfrac14$, $\tfrac13$
and $\tfrac25$ have dedicated proofs in this note, which also rest on exact computer checks. The rows marked ``template'' rest on Proposition~\ref{prop:template} and are
computer-assisted. In each of them, the upper cover and the lower bound $W'(z_0) \ge V$ were checked by two
independently written exact programs, with negative controls that fail as they must. At $\tfrac37$, $\tfrac5{11}$ and
$\tfrac6{13}$ one of the two lower-bound programs checks $W(z_0) \ge V$. The two values $W(z_0)$ and $W'(z_0)$ agree there, because every point
from which some play reaches a cap point has a power of $2k+1$ as denominator, and $z_0$ does not. At $\tfrac49$ the two upper checks
share the certificate data and differ in the checker. The hand steps of Proposition~\ref{prop:template} were
re-checked separately at $\tfrac37$, $\tfrac5{11}$ and $\tfrac6{13}$.}
\label{tab:family}
\end{table}

\paragraph{Continuous and bounded functions.} For every weight from $1 - 1/\sqrt2$, about $0.293$, to $1/\sqrt2$,
about $0.707$, the constant for continuous functions equals the constant for bounded functions
(Proposition~\ref{prop:interval}, Appendix~\ref{app:interval}). Outside that interval the note proves the equality at
$\tfrac14$ and $\tfrac34$, by the explicit function of the first result.

\paragraph{Equal ear weights.} Equal weights give the tightest guarantee. At $t = \tfrac12$ the constant is exactly
$1$, a known result of Boros, Páles and Volkmann \cite{borospalesvolkmann2000}. At every other weight the constant
exceeds $1$, for bounded and for continuous functions (Theorem~\ref{thm:strict}, Appendix~\ref{app:strict}). One
explicit continuous function proves the excess at each such weight: its distance to the nearest line exceeds its defect. Near
$\tfrac12$ the excess over $1$ is at most of the order of the squared distance to $\tfrac12$. The bound is explicit
for every weight between $\tfrac14$ and $\tfrac34$ (Theorem~\ref{thm:cbone}, Appendix~\ref{sec:near}). At $\tfrac25$ that bound gives $1.0556$, against the exact
$1.0415$. The note proves no matching lower bound of the same order.

\paragraph{The best chain bound against the cheap-run bound.} Each step of the recursion keeps a fraction of the next value,
either $t$ or $1 - t$. Near $\tfrac12$ a good chain takes one step that keeps the larger fraction and then as many
steps as it can that keep the smaller one. The longest such run that every point can afford gives an upper bound at
every weight, the cheap-run bound (Appendix~\ref{sec:near}). The best bound that chains of steps can give either
equals the cheap-run bound or falls below it. A conjecture states the weights at which the best chain bound equals the cheap-run bound
(Conjecture~\ref{conj:d2}). An exact computation sorts all $1115$ rational weights between $\tfrac15$ and $\tfrac12$ with denominator at most
$110$ as the conjecture predicts. At the $636$ weights where the conjecture predicts a best chain bound strictly below
the cheap-run bound, the computation proves that strict inequality. At the other $479$ the computation finds the
fixed point the conjecture requires, a point that one such chain carries back to itself. At those weights the two bounds are proved equal only where an exact lower-bound certificate exists, as at $\tfrac13$, $\tfrac37$, $\tfrac5{11}$ and $\tfrac6{13}$, and the note does not prove it at the others (Appendix~\ref{sec:near}). One direction of the conjecture, a sufficient condition for the best chain bound to fall below the cheap-run bound, is
proved at rational weights, except in one configuration named in Appendix~\ref{sec:near} (Lemma~\ref{lem:boundary} and
Theorem~\ref{thm:M}). Where
the proved direction applies, the constant itself lies strictly below its cheap-run bound.

\paragraph{Open.} At $t = \tfrac15$ the exact constant is not known, for bounded or for continuous functions.
Computer-assisted certificates place the bounded constant there between $1.555820$ and $1.555843$. These ends are outward roundings of two exact fractions that lie $2.24 \times 10^{-5}$ apart (Appendix~\ref{sec:third}).

\section{The constant as a tolerance for loudness matching}\label{sec:applied}

We return here to the loudness matches of the introduction. The translation from defect to distance is
proved. Its use with finitely many measured pairs is conditional, and each conditional step is labelled as such.

\paragraph{The structure.} Luce \cite{luce2004} studied \emph{symmetric matches}. A tone of level $x$ goes to the left
ear and one of level $u$ to the right, and the listener sets a single level $x \oplus_s u$, played to both ears, that
sounds equally loud. In one branch of his theory, his Equation~41 says that a loudness scale $\psi$ averages these
matches with a fixed weight $\eta$:
\[
\psi(x \oplus_s u) = \eta\,\psi(x) + (1 - \eta)\,\psi(u).
\]
The weight $\eta$ is the left ear's share of binaural loudness. With $\eta = \tfrac12$ the ears count equally, with
$\eta = \tfrac5{11}$ the left ear carries about $45\%$ of the weight, and with $\eta = \tfrac14$ it carries $25\%$, as for a listener whose right ear dominates strongly. Since $C_b(\eta) = C_b(1 - \eta)$, swapping the ears changes nothing below. Luce's 2008 correction \cite{luce2008} reports that his program's
loudness data reject this branch, so what follows concerns the branch as the theory states it.

\paragraph{The defect of a candidate scale.} Take any bounded candidate scale $g$ on a range $[a, b]$ of levels: the
decibel level, the logarithm of the listener's magnitude estimates, or a loudness model's output. Its defect, the $\varepsilon$ of the opening section,
\[
\delta(g) = \sup_{x, u \in [a, b]} \bigl| g(x \oplus_s u) - \eta\, g(x) - (1 - \eta)\, g(u) \bigr|
\]
is the largest amount, in $g$'s own units, by which $g$ fails to average the matches. So $\delta = 0.5$~dB means that
no match misses the $\eta$-weighted average of its parts by more than half a decibel when loudness is scored by $g$.

\paragraph{The translation (proved).} Suppose Equation~41 holds exactly on all pairs of $[a, b]$, with $a < b$, for a continuous,
strictly increasing $\psi$. Then there are $\alpha$ and $\beta$ with
\[
\bigl| g(x) - \alpha - \beta\,\psi(x) \bigr| \le C_b(\eta)\, \delta(g) \qquad \text{for every } x \in [a, b],
\]
and no smaller factor holds for every $g$. In words, a scale that averages the matches to within $\delta$ is within $C_b(\eta)\,\delta$ of some rescaling $\alpha + \beta\psi$ of the listener's matching scale. Appendix~\ref{app:translation} gives the proof.

\paragraph{Increasing scales (proved).} A candidate scale rises with the level. Restricting $g$ to such scales does not lower
the continuous constant. In the normalised loudness $v$ (the listener's scale rescaled to run from $0$ to $1$ over the range), a candidate scale is a strictly increasing function on $[0,1]$. Over continuous
strictly increasing functions, the supremum of the ratio of distance to defect is still $C_{\mathrm{cont}}(\eta)$
(Proposition~\ref{prop:increasing} in Appendix~\ref{app:increasing}). The continuous constant equals $C_b(\eta)$ at every weight where this note evaluates both constants exactly, and on the whole band of Proposition~\ref{prop:interval}. For an increasing scale that reaches the continuous constant at weight $\tfrac13$, take the 11-knot function $h$ of Appendix~\ref{sec:third}. The scale
$g(v) = v + h(v)/100$ rises with slope at least $\tfrac{91}{500}$. At weight $\tfrac13$ its defect is $\tfrac1{100}$
and its distance from the nearest affine map is $\tfrac{3}{280}$, a ratio of $\tfrac{15}{14}$. The claim concerns
the ratio only: shrinking $h$ shrinks the defect and the distance together, so it says nothing about how large either
is for a real scale. A narrower class, such
as scales with bounded curvature, could still have a smaller constant.

\paragraph{Worked numbers.} At $\eta = \tfrac5{11}$ the constant is $\tfrac{315227}{314602} \approx 1.00199$, so a
scale with $\delta = 0.5$~dB lies within $0.501$~dB of an affine rescaling of the listener's scale. At $\eta = \tfrac14$ the constant is
$1.33285$, and the same $\delta$ allows up to about $0.666$~dB. The general upper bound for a bounded range of levels, $1/(2\min(\eta, 1 - \eta))$ from
Lemma~\ref{lem:closed}, gives $0.55$~dB and $1.00$~dB. The exact constants tighten the tolerance by $9\%$ and $33\%$.
At the more lopsided of these two weights, the same averaging error can hide a larger scale error.

\paragraph{Finite data (conditional).} An experiment tests finitely many pairs, so the measured defect
$\hat\delta$ can miss the worst pair and understate $\delta$. The bound then holds for $\hat\delta$ under a sufficient
interpolation assumption: the tested pairs contain the worst one, or a proved bound on the misses at untested pairs is
added to $\hat\delta$. Trial noise also changes $\hat\delta$. A simulation with Gaussian noise at the
per-trial spread printed by Steingrimsson and Luce \cite{steingrimssonluce2005} (Table~1, from their test of the Thomsen condition with stimuli at $47$--$74$~dB; median standard deviation about $1.3$~dB, median $40$ trials per mean) on a nine-level grid from $40$ to $80$~dB shows that a scale which averages the
matches exactly still has a measured $\hat\delta$ of about $1.6\%$ of its range at the median of $2000$ simulated experiments and, in one experiment in twenty, of $2.2\%$ or more at $\eta = \tfrac5{11}$ and $2.3\%$ or more at $\eta = \tfrac14$. A measured defect of that size is what noise alone can produce.
These noise sizes ($1.6\%$, $2.2\%$ and $2.3\%$) are conditional on the noise model and the grid. Because $\hat\delta$ is a maximum over the tested pairs,
adding pairs can only raise it, so the noise allowance must be set for the grid actually used.

\paragraph{A finite grid (proved).} A bound on the slope of the candidate scale can replace the interpolation
assumption. Work in the normalised loudness $v$, where the candidate scale is a function $f$ on $[0,1]$. Suppose $f$
changes by at most $L$ times any change in $v$ (it is $L$-Lipschitz), and every $v$ lies within $\gamma$ of a tested
level. Let $\hat\delta_G$ be the largest miss over all pairs of tested levels; $f$ is read at the level the listener
set in each match. Without trial noise, the defect is then at most $\hat\delta_G + 2L\gamma$, and the distance to the nearest
rescaling is at most $C_b(\eta)(\hat\delta_G + 2L\gamma)$ (Proposition~\ref{prop:grid} in Appendix~\ref{app:grid}).
Three limits remain. A grid evenly spaced in decibels need not be evenly spaced in $v$. A slope bound $L_g$ for $g$
in decibels gives $L = L_g\,(\psi(b) - \psi(a))/m$ when $\psi$ rises at least at rate $m > 0$ throughout $[a, b]$.
Without such a rate it need not give any slope bound in $v$.
And the bound removes neither trial noise nor the error in the fitted $\psi$ and $\eta$.

\paragraph{A test (conditional).} Estimate the listener's scale $\psi$ from a second task, for instance a power
function fitted to ratio productions; Steingrimsson and Luce \cite{steingrimssonluce2006} give conditions under which
the scale is a power function. Measure symmetric matches over every pair of a level grid and fit $\eta$. For another
scale $g$, compute $\hat\delta$ and the distance $\hat E$ of $g$ from the best affine function of the estimated
$\psi$. The translation predicts $\hat E \le C_b(\eta)\,\hat\delta$, up to the noise allowance and under the
interpolation assumption. A violation counts as evidence only if it exceeds the noise and grid allowances for every $\psi$ and
$\eta$ that the data allow (a joint confidence region), with $\psi$ estimated from the second task and not from the
matches. Such a violation means that the matches do not average on the production scale with any of those weights:
either Equation~41 fails, or the scale behind the matches is not the scale behind the productions. A bound that holds
confirms neither Equation~41 nor a shared scale. The test is a quantitative form of the question whether one scale serves
two tasks, which Steingrimsson and Luce \cite{steingrimssonluce2005} (Section~5) raise for summations and productions.
In simulation the test detects a large mismatch. When the matches average on a power function of exponent $0.6$ and
the analyst assumes $0.3$, the bound failed in $1000$ of $1000$ noisy replications at both weights. In both cases the scale
$g$ scored is the power function the matches average on. When the analyst assumes that same function, $g$ is an affine
function of $\psi$, so $\hat E = 0$ and the bound held in all $1000$ replications at both weights. In the model, the decibel scale sits far inside the bound: against a power-$0.3$ loudness and without noise it gives $E/\delta \approx 0.51$ at $\eta = \tfrac5{11}$ and $0.55$ at
$\eta = \tfrac14$, against ceilings of $1.002$ and $1.333$. We found no openly licensed trial-level dataset of symmetric
matches over a grid of pairs, so the test has not been run on real data.

\section{Scope}\label{sec:scope}

The note gives dedicated proofs of the constant at three weights, $\tfrac14$, $\tfrac13$ and $\tfrac25$,
for bounded and for continuous functions alike. Table~\ref{tab:family} adds $\tfrac37$, $\tfrac49$, $\tfrac5{11}$ and $\tfrac6{13}$ for both classes; those rows are proved by Proposition~\ref{prop:template}, whose hypotheses are verified in exact arithmetic by
independently written programs as the caption of Table~\ref{tab:family} details. The note gives no formula for $C_b(t)$ in general. It gives the upper bound of Theorem~\ref{thm:cbone} between $\tfrac14$ and $\tfrac34$ ($1$ plus a multiple of the squared distance to $\tfrac12$), the explicit lower bound above $1$ of Theorem~\ref{thm:strict} at every weight other than $\tfrac12$, a proved sufficient condition for the cheap-run bound to be strict (Theorem~\ref{thm:M}), and a conjectured rule (Conjecture~\ref{conj:d2}) for when the best chain bound reaches the cheap-run bound. At $\tfrac15$ both $C_b$ and $C_{\mathrm{cont}}$ remain open.

The method itself, endpoint recursions for one-sided bounds as in H\'azy \cite{hazy2005}, and
finite vertex checks for piecewise-linear functions, is standard. The new results are the values
at $t = \tfrac14$, $\tfrac13$ and $\tfrac25$, each for bounded and for continuous functions and each sharp for the two-sided
defect and the affine target, and the periodic orbit that produces the value at $\tfrac14$.

At $t = \tfrac25$ the
bounded extremal function constructed here is discontinuous: the Bellman function with an optional stop at
two cap points. Adding ramp stops of slope $183$ to its recursion gives a continuous extremal function, so continuity costs nothing
at this weight. Proposition~\ref{prop:interval} gives $C_{\mathrm{cont}}(t) = C_b(t)$ at every weight from $1 - 1/\sqrt2$ to
$1/\sqrt2$, and outside that interval the note proves it only at $\tfrac14$ and $\tfrac34$. The equality holds
whenever the extremal one-sided function of \cite{dhr2006}, which they prove lower semicontinuous,
also satisfies the lower inequality: smoothing it into a function of bounded slope keeps both sides of
the defect bound (Remark in Appendix~\ref{sec:twofifths}). At $\tfrac25$ that function is $W'$, so the continuous half of
Theorem~\ref{thm:twofifths} also follows, as a short corollary, from \cite[Theorem~2.4 and Proposition~2.6]{dhr2006} and the bounded half. The
ramp construction adds a continuous function that attains the supremum.

As a by-product, the one-sided extremal height of \cite{dhr2006} for the weight pair $(\tfrac14,\tfrac34)$ is
also $\tfrac{174484}{65455}$, the peak of the explicit function and twice the constant at that weight. Appendix~\ref{sec:lower} gives the proof.

The proof is
computer-assisted: Table~\ref{tab:cover} is five rational inequalities a reader can check, but the
875-knot witness needs the supplied exact checker. At $\tfrac25$ the case analyses are by hand, and
the cover and the twelve trees (72 branching nodes) are checked by a supplied exact script, which also checks the splitting bound (F6). Two further scripts, written independently
of each other, check the ramped trees of Appendix~\ref{app:ramp}. Section~\ref{sec:applied} is an application: its
translation is proved, while its reading of finitely many measured pairs is conditional on the interpolation and noise
assumptions stated there.
The appendix opens with the list of supplementary files that check each certificate.

\clearpage
\appendix
\section*{About the appendices}

The appendices hold the proofs of the results stated in Section~\ref{sec:results}. Section~\ref{sec:quotient} and
Lemma~\ref{lem:contraction} are stated and proved for every weight $t \in (0,1)$, with
$\Def = \Def_t$, and so is Proposition~\ref{prop:zero} in Appendix~\ref{app:zero}; Sections~\ref{sec:third} and~\ref{sec:twofifths} use them at $\tfrac13$ and
$\tfrac25$. Sections~\ref{sec:upper}--\ref{sec:orbit} use $t = \tfrac14$ and $\Def = \Def_{1/4}$, so the inner point is $z = (x+3y)/4$.

\paragraph{Supplementary material.} The files below are the arXiv ancillary files of this paper
(directory \texttt{anc/}, with a \texttt{README.txt} giving each command and its expected output): exact witness, both validators and their outputs, the
five-row checker with its controls and a second, 21-row certificate of the same bound with its checker, the 11-knot witness for $t = \tfrac13$ with its exact checker and output and a second, 61-knot witness of the same bound with its checker,
\texttt{p34\_note\_checks.py}, which re-derives the orbit
table, the cycle identity and $\E(h^\ast) = V/2$ with two controls that must fail,
\texttt{p34\_note\_checks\_printed.py}, which checks the bound at $\tfrac12$ in
Section~\ref{sec:orbit}, the orbit point $z_0$ and the uncapped values at the cap points,
\texttt{p34\_note\_fig2\_values.py}, which brackets every value plotted in Figure~\ref{fig:dips}, and, for
Section~\ref{sec:twofifths}, the exact checker of the cover, the trees and (F6) at $t = \tfrac25$ with
its output, two independent exact checkers of the ramped trees of Appendix~\ref{app:ramp} with their outputs and a script that runs both at the exact threshold, and the
99-knot ($t = \tfrac25$) and the 105-knot ($t = \tfrac15$) continuous witnesses with
their exact checkers and outputs. The ancillary files also hold the certificates, checkers and outputs behind the template rows of Table~\ref{tab:family}, the exact escape computations behind the weight counts of Section~\ref{sec:near} (directory \texttt{escape}), the two certificates of the $\tfrac15$ bracket of Section~\ref{sec:third} (directory \texttt{onefifth}), and the simulation of Section~\ref{sec:applied} (\texttt{simulation/p34\_tolerance\_sim.py} with its recorded output). The script fixes every random seed, so a rerun gives the printed numbers.

\section{Reduction to functions pinned at the endpoints}\label{sec:quotient}

The constant compares a distance to the nearest line with a defect. The first step replaces the
distance by something checkable on three points at a time.

\begin{lemma}[three-point formula]\label{lem:three}
For every bounded $f$ on $[0,1]$,
\[
\E(f) = \tfrac12 \sup_{0 \le x < y < z \le 1} \bigl| f(y) - \ell_{x,z}f(y) \bigr| ,
\]
where $\ell_{x,z}f$ is the chord of $f$ through $x$ and $z$.
\end{lemma}

In words: the best line misses $f$ by exactly half of the worst amount by which $f$ bulges away
from one of its own chords (Figure~\ref{fig:defect}, right).

\begin{proof}
Write $r(x,y,z) = f(y) - \ell_{x,z}f(y)$ and $s = \tfrac12\sup|r|$. Subtracting an affine map from
$f$ leaves $r$ unchanged, and $|r| \le 2\|f - a\|_\infty$ for every affine $a$, because $\ell_{x,z}$
is a convex combination of two values. Hence $s \le \E(f)$.

For the reverse inequality fix $\varepsilon \ge s$. For each $u \in [0,1]$ the set
$S_u = \{(\alpha,\beta) : |f(u) - \alpha - \beta u| \le \varepsilon\}$ is a closed strip in the plane.
Any three strips meet: for $x<y<z$ the line $\ell_{x,z}f + \tfrac12 r(x,y,z)$ misses $f$ by
$\tfrac12|r| \le s \le \varepsilon$ at all three points. By Helly's theorem in the plane, every finite
family of strips then has a common point. The strips $S_0$ and $S_1$ have independent normals, so
$P = S_0 \cap S_1$ is a compact parallelogram. The compact sets $S_u \cap P$ have the finite
intersection property, so they share a point $(\alpha,\beta)$, and that line lies within
$\varepsilon$ of $f$ everywhere. Taking $\varepsilon = s$ gives $\E(f) \le s$, and shows that a nearest
affine map exists.
\end{proof}

No continuity or measurability is used, so the lemma covers every bounded function. The lemma restates the sandwich theorem of Nikodem and Wąsowicz \cite{nikodemwasowicz1995}
(Theorem~1, p.~160), applied to $f$ and $f + 2s$, whose proof uses the same Helly step.

\begin{proposition}[endpoint reduction]\label{prop:quotient}
Fix $t \in (0,1)$ and write $\Def = \Def_t$. Call $h$ \emph{admissible} if it is bounded,
$h(0)=h(1)=0$ and $\Def(h)\le 1$, and let
$M^\ast = \sup\{\|h\|_\infty : h \text{ admissible}\}$. Then
$C_b(t) = M^\ast/2$.
\end{proposition}

\begin{proof}
Lower bound. Take $h$ as in the definition of $M^\ast$. The triple $(0,y,1)$ in
Lemma~\ref{lem:three} has chord zero, so $\E(h) \ge |h(y)|/2$ for every $y$, hence
$\E(h) \ge \|h\|_\infty/2$, and $\E(h)/\Def(h) \ge \E(h)$ when $\Def(h) > 0$. If $\Def(h) = 0$,
apply this to $(1-\varepsilon)h + \varepsilon k$, with $k$ the indicator of $(0,1)$: its defect is
exactly $\varepsilon$, and its sup norm tends to $\|h\|_\infty$ as $\varepsilon \to 0$. So
$C_b \ge M^\ast/2$.

Upper bound. Let $f$ be bounded with $\Def(f) = \delta > 0$, and fix $x<y<z$. Put
$g(s) = f(x + s(z-x)) - \ell_{x,z}f(x+s(z-x))$ for $s \in [0,1]$. Then $g(0) = g(1) = 0$. The
defect is unchanged when an affine map is subtracted, the affine change of variable
$s \mapsto x + s(z-x)$ carries weighted means to weighted means, and the supremum defining
$\Def(g)$ runs over a subset of the pairs for $f$. So $\Def(g) \le \delta$, and
$|r(x,y,z)| = |g((y-x)/(z-x))| \le M^\ast\delta$. Lemma~\ref{lem:three} gives
$\E(f) \le M^\ast\delta/2$.
\end{proof}

The reduction is a statement about the supremum. For one fixed $h$ with $h(0)=h(1)=0$, the
distance $\E(h)$ can exceed $\|h\|_\infty/2$, for instance when $h$ takes both signs. Both
directions of the proof are needed.

The defect is also unchanged by reflection: for $\tilde h(z) = h(1-z)$,
\begin{equation}\label{eq:reflection}
\tilde h\bigl(tx+(1-t)y\bigr) - t\tilde h(x) - (1-t)\tilde h(y)
= h\bigl(t x' + (1-t) y'\bigr) - t h(x') - (1-t) h(y'), \quad x' = 1-x,\ y' = 1-y,
\end{equation}
so $\Def(\tilde h) = \Def(h)$. Both $-h$ and $\tilde h$ are admissible whenever $h$ is.

Finally, zero defect forces an affine map at every weight: for each $t \in (0,1)$, a bounded $f$
with $\Def_t(f) = 0$ is affine (Proposition~\ref{prop:zero}, proved in Appendix~\ref{app:zero}). So
the sentence after \eqref{eq:constant} holds for every bounded $f$, including those with zero
defect, which lie at distance $0$. The idea is that one weight, used over and over, already reaches
every weight. Páles's Bernstein--Doetsch-type theorem \cite{pales2000} (Corollary~1, p.~201)
turns the exact equation at the single weight $t$ into the exact equation at every weight on the
open interval $(0,1)$, where a function that is both convex and concave is affine. The equation with
one argument at an endpoint then puts the two endpoint values on the same line. Boundedness is
used only to apply Páles's theorem, and it cannot simply be dropped: for rational $t$, a
discontinuous additive function, restricted to $[0,1]$, satisfies the exact equation and is not
affine. At $\tfrac14$, $\tfrac13$ and $\tfrac25$ the upper certificates also give a direct proof:
each chord residual $g$ in the proof of Proposition~\ref{prop:quotient} satisfies
$\Def(g/\eta) \le 1$ for every $\eta > 0$, so $\|g\|_\infty \le \eta M^\ast$ with $M^\ast$ finite
(Sections~\ref{sec:upper}, \ref{sec:third} and~\ref{sec:twofifths}), hence $g = 0$.

\section{Upper bound: five chains}\label{sec:upper}

\begin{figure}[t]
\centering
\includegraphics[width=\linewidth]{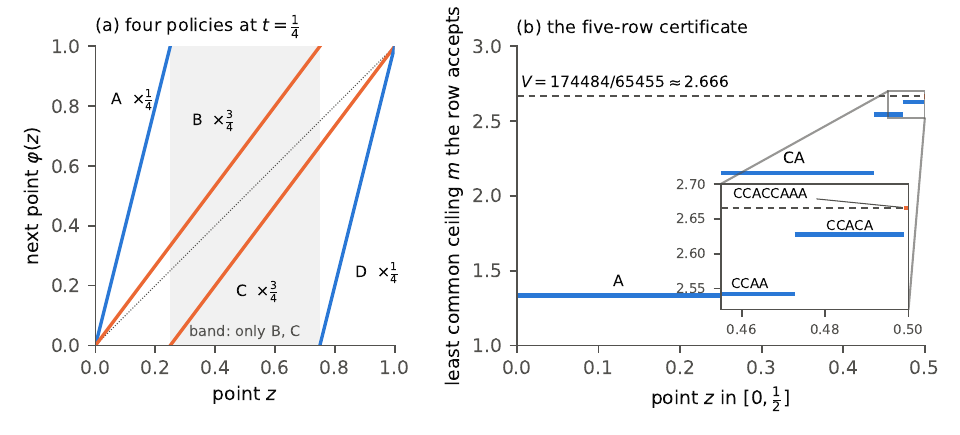}
\caption{\textbf{The four policies and the upper certificate at $t = \tfrac14$.} Left: each policy sends a point
$z$ to the next point $\varphi(z)$, on its own domain. Policies A and D (blue) keep a quarter of the unknown value;
B and C (orange) keep three quarters. In the shaded band $(\tfrac14, \tfrac34)$ only B and C are legal. Right: each
bar shows the least common ceiling $m$ that its row of Table~\ref{tab:cover} accepts, with $A_w + \rho_w m \le m$, namely
$A_w/(1-\rho_w)$. The bars
climb toward $z = \tfrac12$, and only the last row, the word CCACCAAA on $[\tfrac{511}{1024}, \tfrac12]$ (orange,
magnified in the inset), reaches $V = 174484/65455 \approx 2.666$. No bar lies above $V$, so
Lemma~\ref{lem:contraction} bounds every admissible function by $V$.}
\label{fig:policies}
\end{figure}

Let $h$ be admissible (bounded, $h(0)=h(1)=0$, $\Def(h) \le 1$). Setting one of $x, y$ to an endpoint in
the defect inequality $h(z) \le 1 + \tfrac14 h(x) + \tfrac34 h(y)$ removes one term and leaves a
recursion. There are four ways to do it, called \emph{policies}:
\begin{center}
\begin{tabular}{@{}cllll@{}}
\toprule
policy & choice & domain & next point $\varphi(z)$ & inequality \\
\midrule
A & $y = 0$ & $z \le \tfrac14$ & $4z$ & $h(z) \le 1 + \tfrac14 h(4z)$ \\
B & $x = 0$ & $z \le \tfrac34$ & $\tfrac43 z$ & $h(z) \le 1 + \tfrac34 h(\tfrac43 z)$ \\
C & $x = 1$ & $z \ge \tfrac14$ & $\tfrac{4z-1}{3}$ & $h(z) \le 1 + \tfrac34 h(\tfrac{4z-1}{3})$ \\
D & $y = 1$ & $z \ge \tfrac34$ & $4z - 3$ & $h(z) \le 1 + \tfrac14 h(4z-3)$ \\
\bottomrule
\end{tabular}
\end{center}
Each line follows from \eqref{eq:defect} because $h$ vanishes at the endpoint chosen.
Figure~\ref{fig:policies}(a) shows the four maps. Policies A and D stretch distances by $4$ and keep a quarter of
the unknown value; B and C stretch by $\tfrac43$ and keep three quarters. Applying a
word $w = P_1 \cdots P_k$ of policies in order, each to the point the previous one produced and each legal there (the point lies in the policy's domain), gives
\begin{equation}\label{eq:word}
h(z) \le A_w + \rho_w\, h\bigl(\varphi_w(z)\bigr), \qquad
A_w = 1 + c_1 + c_1c_2 + \cdots + c_1\cdots c_{k-1}, \quad \rho_w = c_1 \cdots c_k ,
\end{equation}
where $c_i \in \{\tfrac14, \tfrac34\}$ is the multiplier of $P_i$ and $\varphi_w = \varphi_{P_k} \circ \cdots \circ \varphi_{P_1}$ is the composed map. At another weight $t$ the same
four substitutions give the same table with $t$ and $1-t$ in place of $\tfrac14$ and $\tfrac34$
(Sections~\ref{sec:third} and~\ref{sec:twofifths} write it out), and \eqref{eq:word} holds with
$c_i \in \{t, 1-t\}$. A chain that pays $A_w$ in
defect units and keeps only the fraction $\rho_w$ of the unknown value is a good chain when
$\rho_w$ is small.

\begin{lemma}[contraction]\label{lem:contraction}
Fix $t \in (0,1)$, with policies and admissibility taken at weight $t$, and let $V > 0$. Suppose
every $z \in [0,\tfrac12]$ has a legal word $w$ with $A_w + \rho_w V \le V$
and $\rho_w \le \bar\rho < 1$. Then every admissible $h$ satisfies $\|h\|_\infty \le V$.
\end{lemma}

\begin{proof}
Let $m = \sup h$, which is finite because $h$ is bounded, and suppose $m > V$. For $z \le \tfrac12$, \eqref{eq:word} gives
$h(z) \le A_w + \rho_w m \le V + \rho_w(m - V) \le V + \bar\rho(m-V)$, using $\rho_w > 0$ and
$m > V$. The reflected function $\tilde h$ is admissible and covers $z \ge \tfrac12$ in the same
way, with the same upper value $m$. So $m \le V + \bar\rho(m-V) < m$, a contradiction. Applying
the same argument to $-h$ bounds $-h$. The proof uses only $h \le m$, so $h$ need not attain its supremum.
\end{proof}

Table~\ref{tab:cover} lists five subintervals of $[0,\tfrac12]$ and one word of at most eight letters for each.
Figure~\ref{fig:policies}(b) shows the common ceiling each row requires: it rises toward $z = \tfrac12$, and only the last row
reaches $V$.
Each word is legal on the whole closed subinterval: the maps $\varphi$ are increasing, so legality
is checked at the two endpoints of every intermediate image. Each word has $\rho_w \le \tfrac14$,
and each satisfies $A_w + \rho_w V \le V$ for
\[
V = \frac{174484}{65455} .
\]
These five rational inequalities can be checked by hand, and the supplied exact script \texttt{verify\_\allowbreak five\_\allowbreak row\_\allowbreak certificate.py} checks them too. A control that deletes the last row, and one that lowers $V$ by $10^{-6}$, each make the check fail. Lemma~\ref{lem:contraction} and
Proposition~\ref{prop:quotient} give
\[
C_b(\tfrac14) \le V/2 = \tfrac{87242}{65455}.
\]
That is the upper half of Theorem~\ref{thm:main}: no admissible function can rise above $V$, so
every bounded function lies within $\tfrac{87242}{65455}$ times its defect of some affine map.

\begin{table}[t]
\centering
\small
\begin{tabular}{@{}rllllll@{}}
\toprule
\# & from & to & word & $A_w$ & $\rho_w$ & $A_w/(1-\rho_w)$ \\
\midrule
1 & $0$ & $1/4$ & A & $1$ & $1/4$ & $4/3$ \\
2 & $1/4$ & $7/16$ & CA & $7/4$ & $3/16$ & $28/13$ \\
3 & $7/16$ & $121/256$ & CCAA & $157/64$ & $9/256$ & $628/247$ \\
4 & $121/256$ & $511/1024$ & CCACA & $655/256$ & $27/1024$ & $2620/997$ \\
5 & $511/1024$ & $1/2$ & CCACCAAA & $43621/16384$ & $81/65536$ & $174484/65455$ \\
\bottomrule
\end{tabular}
\caption{The upper certificate. Each closed subinterval of $[0,\tfrac12]$ carries one
word of the policies A--D, legal throughout the subinterval, with
$A_w + \rho_w V \le V$ for $V = 174484/65455$. Consecutive rows share an endpoint, so the rows
cover $[0,\tfrac12]$. The last column is the smallest $V$ for which the row's inequality holds; only the last row
holds with equality.}
\label{tab:cover}
\end{table}

\section{Lower bound: one explicit function}\label{sec:lower}

The lower bound needs one admissible function whose height reaches $V$. We use a continuous
piecewise-linear function $h^\ast$ with 875 rational knots, $0$ and $1$ among them, with
$h^\ast(0) = h^\ast(1) = 0$, $h^\ast \ge 0$, and maximum $h^\ast(z^\ast) = V$ at
$z^\ast = 32704/65455$. The knots and exact values are supplementary data (file
\texttt{p34\_routeC2\_witness\_EXACT\_87242\_65455.txt}, 1.1 MB). The witness was found by linear
programming and then solved exactly on its optimal basis; only the exact checks below are used.

\begin{lemma}[finite check]\label{lem:vertices}
Let $h$ be continuous and piecewise linear with knot set $Q \ni 0, 1$. Then $\Def(h)$ is attained
at a point $(x,y) \in [0,1]^2$ of one of three kinds: $x = a$ and $y = b$; $x = a$ and
$(a+3y)/4 = c$; or $y = b$ and $(x+3b)/4 = c$, with $a,b,c \in Q$.
\end{lemma}

\begin{proof}
The lines $x = a$, $y = b$ and $x + 3y = 4c$ for $a,b,c \in Q$ cut the square into convex polygons.
The square's own sides are among these lines because $0,1 \in Q$. On each polygon the three
arguments $x$, $y$ and $(x+3y)/4$ each stay inside one knot interval, so the defect expression is
affine there and its absolute value is maximised at a vertex. Every vertex is the meeting point of
two lines from different families, which gives the three kinds listed.
\end{proof}

\begin{sloppypar}
An exact integer check of every such vertex gives $\Def(h^\ast) = 1$ (supplementary files
\texttt{p34\_routeC2\_validator2.py} and its output). A separately written exact checker using
rational arithmetic agrees (\texttt{p34\_routeC2\_validator.py}). The two checkers share only the
witness file and the three vertex kinds of Lemma~\ref{lem:vertices}; each relies on nothing beyond
Python's exact integer and rational arithmetic. Raising one knot value by
$10^{-6}$ makes the defect $1000001/1000000$, so the check can fail. Since $h^\ast \ge 0$ and
$\max h^\ast = V$, the constant function $V/2$ lies within $V/2$ of $h^\ast$, and the triple $(0, z^\ast, 1)$
in Lemma~\ref{lem:three} shows nothing does better: $\E(h^\ast) = V/2$ exactly. Because $h^\ast$
is continuous,
\end{sloppypar}
\[
C_{\mathrm{cont}}(\tfrac14) \ge \frac{\E(h^\ast)}{\Def(h^\ast)} = \frac{V}{2} = \frac{87242}{65455},
\]
and $C_b \ge C_{\mathrm{cont}}$. Together with Section~\ref{sec:upper} this proves
Theorem~\ref{thm:main}.

As a by-product, the one-sided extremal height of \cite{dhr2006}
for the weight pair $(\tfrac14,\tfrac34)$ is also $V_{1/4} = \tfrac{174484}{65455}$, the peak of
Section~\ref{sec:lower}. The witness $h^\ast$ gives at least $V_{1/4}$, since it
satisfies the one-sided inequality. For at most $V_{1/4}$: their class consists of bounded functions $h$
at most $0$ at the endpoints with $h\bigl(\tfrac14 x + \tfrac34 y\bigr) \le 1 + \tfrac14 h(x) + \tfrac34 h(y)$ for all $x, y$, Section~\ref{sec:upper} uses only the upper inequality, and each
policy inequality survives when $h(0), h(1) \le 0$ because the endpoint term carries a positive
coefficient.

\section{Where the number comes from}\label{sec:orbit}

The upper and lower bounds meet on one orbit. Start at $z^\ast$ and apply the word CCACCAAA. The
eight points visited, with the witness's values there, are:

\begin{center}
\begin{tabular}{@{}lclr@{}}
\toprule
point $z_i$ & policy & next point & $h^\ast(z_i)$ \\
\midrule
$32704/65455$ & C & $21787/65455$ & $174484/65455$ \\
$21787/65455$ & C & $7231/65455$ & $145372/65455$ \\
$7231/65455$ & A & $28924/65455$ & $106556/65455$ \\
$28924/65455$ & C & $16747/65455$ & $164404/65455$ \\
$16747/65455$ & C & $511/65455$ & $131932/65455$ \\
$511/65455$ & A & $2044/65455$ & $88636/65455$ \\
$2044/65455$ & A & $8176/65455$ & $92724/65455$ \\
$8176/65455$ & A & $32704/65455$ & $109076/65455$ \\
\bottomrule
\end{tabular}
\end{center}
At every step the policy inequality holds with equality, $h^\ast(z_i) = 1 + c_i\, h^\ast(z_{i+1})$,
and the eighth step returns to $z^\ast$ (Figure~\ref{fig:orbit}). So the witness is as tall as the recursion allows along
this cycle. Going once around, \eqref{eq:word} becomes the equation $V = A_w + \rho_w V$, with
four multipliers $\tfrac34$ and four multipliers $\tfrac14$:
\[
\rho_w = \frac{3^4}{4^8} = \frac{81}{65536}, \qquad V = \frac{A_w}{1 - \rho_w} = \frac{174484}{65455}.
\]
The composed map $\varphi_w$ has slope $4^8/3^4$, so its fixed point $z^\ast$ is a fraction
over $4^8 - 3^4 = 65455$, and $32704/65455$ is already in lowest terms. That single subtraction gives the common denominator of the
extremal point and of the constant; the chain's cost $A_w$ gives the numerator.

The cycle also explains the upper certificate. The last row of Table~\ref{tab:cover}, which contains
$z^\ast$, uses exactly this word, and its inequality $A_w + \rho_w V \le V$ holds with equality.
By Section~\ref{sec:lower}, no upper bound of any kind can go lower. The extremal point is not the
midpoint: at $z = \tfrac12$ the nine-step word BBDBBDDDA bounds $h(\tfrac12)$ by
$89294417/33512960$, which is strictly below $V$. A numerical search that places the peak at
$\tfrac12$ therefore cannot reach the constant.

\section{A second weight: $t = \tfrac13$}\label{sec:third}

The same two certificates settle the weight $t = \tfrac13$, where the upper certificate is short
enough to check by hand. Now $z = (x+2y)/3$, and the two policies used are A ($y = 0$): $h(z) \le 1 + \tfrac13 h(3z)$
for $z \le \tfrac13$, and C ($x = 1$): $h(z) \le 1 + \tfrac23 h\bigl(\tfrac{3z-1}{2}\bigr)$ for
$z \ge \tfrac13$. Two rows cover $[0,\tfrac12]$. On $[0,\tfrac13]$ the word A gives
$1 + V/3 \le V$, true for $V \ge \tfrac32$. On $[\tfrac13,\tfrac12]$ the word CA is legal, because C
maps this interval into $[0,\tfrac14]$, and it gives $\tfrac53 + \tfrac29 V \le V$, true for
$V \ge \tfrac{15}{7}$. Here $V$ is the free number of Lemma~\ref{lem:contraction}, not the value of Section~\ref{sec:upper}; take $V = \tfrac{15}{7}$. The reflection identity \eqref{eq:reflection} holds at every weight, so
Lemma~\ref{lem:contraction} and Proposition~\ref{prop:quotient}, whose proofs never use the value
of $t$, give $C_b(\tfrac13) \le \tfrac{15}{14}$. The matching lower bound comes from the continuous
piecewise-linear function $h$ through the 11 rational knots below.

\begin{center}
\begin{tabular}{@{}cc@{\qquad\qquad}cc@{}}
\toprule
$x$ & $h(x)$ & $x$ & $h(x)$ \\
\midrule
$0$ & $0$ & $3/7$ & $15/7$ \\
$1/7$ & $12/7$ & $25/56$ & $401/280$ \\
$9/56$ & $281/280$ & $109/168$ & $15919/9240$ \\
$53/168$ & $1129/840$ & $2/3$ & $23/30$ \\
$1/3$ & $1$ & $55/56$ & $409/280$ \\
 & & $1$ & $0$ \\
\bottomrule
\end{tabular}
\end{center}

The function $h$ has $h(0) = h(1) = 0$, $0 \le h \le \tfrac{15}{7}$ and peak $h(\tfrac37) = \tfrac{15}{7}$. With the lines
$x + 2y = 3c$ in place of $x + 3y = 4c$, Lemma~\ref{lem:vertices} leaves 212 arrangement
vertices to check, and an exact check of all of them gives defect exactly $1$. The supplied script
\texttt{p34\_routeT\_check\_t1-3\_11knot.py} reads the witness from the file
\texttt{p34\_routeT\_witness\_t1-3\_11knot\_EXACT.txt}, lists these vertices in two separately written ways and
fails when $h(\tfrac37)$ is raised by $10^{-6}$. As in Section~\ref{sec:lower}, the triple $(0, \tfrac37, 1)$ gives
$\E(h) = \tfrac{15}{14}$. So
\[
C_b(\tfrac13) = C_b(\tfrac23) = C_{\mathrm{cont}}(\tfrac13) = \tfrac{15}{14}.
\]
The binding orbit is $\{\tfrac37, \tfrac17\}$ under the word CA, and its denominator is
$3^2 - 2 = 7$, the analogue of $4^8 - 3^4$. Section~\ref{sec:twofifths} settles the weight
$\tfrac25$ for bounded and continuous functions; at the weight $\tfrac15$ neither $C_b$ nor $C_{\mathrm{cont}}$ is determined here.
For bounded functions, computer-assisted certificates give
\[
\frac{15558200935}{10000000008} \le C_b(\tfrac15) \le \frac{158267392535}{101724561366},
\]
an interval of width about $2.24 \times 10^{-5}$. The lower end is a 421-knot witness and the upper end an exact linear
program over a 50-row cover of $[0, \tfrac12]$; both certificates are among the ancillary files.

\section{\texorpdfstring{A third weight: $t = \tfrac25$, from a discontinuous extremal function to a continuous one}{A third weight: t = 2/5, from a discontinuous extremal function to a continuous one}}\label{sec:twofifths}

At $t = \tfrac25$ the upper certificate works as before, but the lower bound needs a function of a
different kind. Now $z = (2x+3y)/5$, and we write $q = 1 - t = \tfrac35$. The four policies of
Section~\ref{sec:upper} become
\begin{center}
\begin{tabular}{@{}cll@{\qquad}cll@{}}
\toprule
policy & domain & inequality & policy & domain & inequality \\
\midrule
A & $z \le \tfrac25$ & $h(z) \le 1 + \tfrac25 h(\tfrac52 z)$ &
C & $z \ge \tfrac25$ & $h(z) \le 1 + \tfrac35 h(\tfrac{5z-2}{3})$ \\
B & $z \le \tfrac35$ & $h(z) \le 1 + \tfrac35 h(\tfrac53 z)$ &
D & $z \ge \tfrac35$ & $h(z) \le 1 + \tfrac25 h(\tfrac{5z-3}{2})$ \\
\bottomrule
\end{tabular}
\end{center}

\begin{theorem}\label{thm:twofifths}
\[
C_b(\tfrac25) = C_b(\tfrac35) = C_{\mathrm{cont}}(\tfrac25) = C_{\mathrm{cont}}(\tfrac35)
= \frac{254269730}{244126801} = 1.0415477\ldots
\]
Among continuous functions the supremum is attained, by a function that is $183$-Lipschitz: it changes by at most $183$ times
the distance between any two points.
\end{theorem}

In words, continuity costs nothing at this weight. The proof has a bounded half and a continuous half. The bounded half
builds a discontinuous witness $W'$ that reaches the upper bound. The continuous half adds ramp stops of slope $183$ to
the recursion behind $W'$ and shows that neither the defect bound nor the peak changes. It is sketched at the end of this section
and proved in full in Appendix~\ref{app:ramp}.

\paragraph{Upper bound.} Table~\ref{tab:cover25} covers $[0,\tfrac12]$ with twelve rows. Each row
carries one word of at most twelve letters, legal on the whole closed row, with
$A_w + \rho_w V \le V$ for
\[
V = \frac{508539460}{244126801} = 2.0830955\ldots
\]
Lemma~\ref{lem:contraction} and Proposition~\ref{prop:quotient}, which hold at every weight, give
$C_b(\tfrac25) \le V/2$: no admissible function rises above $V$. The bound is reached on a periodic
orbit. The word CACAAABDADAA has three multipliers $\tfrac35$ and nine multipliers $\tfrac25$, so
$\rho_w = 2^9 3^3/5^{12}$, and $V = A_w/(1-\rho_w)$ over the denominator
$244126801 = 5^{12} - 2^9 3^3$, the analogue of $4^8 - 3^4$. The orbit starts at
$z_0 = 122033350/244126801$, just below $\tfrac12$, inside the row that carries this word.

\begin{table}[t]
\centering
\small
\setlength{\tabcolsep}{4pt}
\begin{tabular}{@{}rlll@{\quad}rlll@{}}
\toprule
\# & from & to & word & \# & from & to & word \\
\midrule
1 & $0$ & $2/5$ & A & 7 & $63971/128000$ & $7997/16000$ & CACAAACAAAAD \\
2 & $2/5$ & $62/125$ & CAA & 8 & $7997/16000$ & $63981/128000$ & BDBDDDCADAAA \\
3 & $62/125$ & $249/500$ & BDBDDDA & 9 & $63981/128000$ & $31993/64000$ & CACAAABDADAA \\
4 & $249/500$ & $499/1000$ & BDCADAD & 10 & $31993/64000$ & $7999/16000$ & BDBDDDCADAAD \\
5 & $499/1000$ & $999/2000$ & CACAAAA & 11 & $7999/16000$ & $15999/32000$ & CACAAABDADAD \\
6 & $999/2000$ & $63971/128000$ & BDCADAD & 12 & $15999/32000$ & $1/2$ & BDBDDDBDDDAA \\
\bottomrule
\end{tabular}
\caption{The upper certificate at $t = \tfrac25$. Each closed row carries one word of the policies
A--D, legal throughout the row, with $A_w + \rho_w V \le V$ for $V = 508539460/244126801$.
Consecutive rows share an endpoint, so the rows cover $[0,\tfrac12]$. Rows~7--12 hold with
equality; row~9 contains the extremal point $z_0$.}
\label{tab:cover25}
\end{table}

\begin{figure}[t]
\centering
\includegraphics[width=\linewidth]{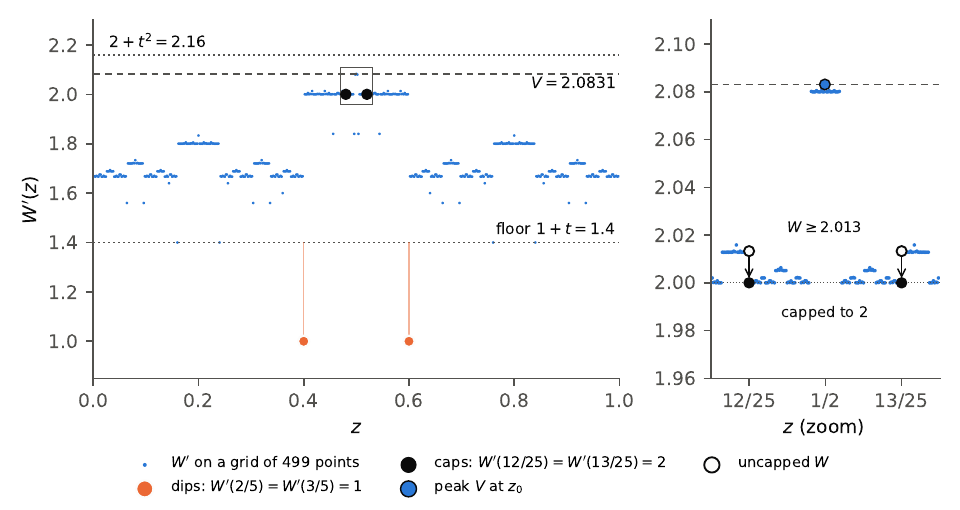}
\caption{\textbf{The bounded extremal function at $t = \tfrac25$ has two dips and two caps.} Left: the Bellman function with optional stops, $W'$, at 499 evenly spaced points (blue). Each value is bracketed in exact
rational arithmetic, by a branch and bound over all plays of at most 14 steps whose unfinished plays are
scored $1$ (lower bound) and $V$ (upper bound); every bracket is narrower than $10^{-3}$ (supplementary file
\texttt{p34\_note\_fig2\_values.py}, which lists both brackets at every point of both grids).
At the dips $\tfrac25$ and $\tfrac35$ (orange) one policy lands on an endpoint, so $W' = 1$ there,
while every other interior point lies on or above the floor $1 + t = 1.4$. The whole function stays below
$2 + t^2 = 2.16$, which is why, among interior pairs, only pairs of dips can bind. Right: the boxed region, on a finer
grid of spacing $1/3000$. Without
the optional stops, $W$ exceeds $2.013$ at $\tfrac{12}{25}$ and $\tfrac{13}{25}$ (open circles), the two points
where the dips combine; letting plays stop there at cost $2$ brings both values to $2$ (filled) and restores the defect bound. The peak $V$ is
reached at $z_0$, just below $\tfrac12$. The drops at the dips make $W'$ discontinuous. The continuous extremal function
$H_{183}$ (end of this section) adds ramp stops of slope $183$ to the recursion behind $W'$ and has the same peak $V$ at $z_0$.}
\label{fig:dips}
\end{figure}

\paragraph{The idea of the lower bound.} The lower bound needs one admissible function as tall as
$V$. The natural candidate is the \emph{Bellman function} $W(z)$, the smallest upper bound on $h(z)$
that chains of policies give: the infimum of the costs of plays from $z$, defined below, without
the optional stop at a cap point. At $\tfrac14$ and $\tfrac13$ a continuous piecewise-linear function
reached its peak. At $\tfrac25$ such searches on fixed grids stop short: a 99-knot
witness found by one of them reaches only the ratio $1.0376$ (supplementary file \texttt{p34\_routeQ\_check\_cont\_t2-5.py}).
Figure~\ref{fig:dips} shows the obstacle. At $z = \tfrac25$ and
$z = \tfrac35$ one policy lands exactly on an endpoint, so $W = 1$ there. Everywhere else in $(0,1)$,
$W \ge 1 + t = \tfrac75$. These two points are \emph{dips}. Every admissible $h$ has
$h(\tfrac25) \le 1$ and $h(\tfrac35) \le 1$, by policies A and B. A continuous $h$ therefore
cannot rise much above $1$ close to the dips, where $W$ is at least $\tfrac75$. It has to climb out of each dip, and the
end of this section shows that a climb of slope $183$ costs no height. A bounded $h$ need not climb at all, so we start from $W$ and let a play stop early, at cost $2$, at two
further points, $\tfrac{12}{25}$ and $\tfrac{13}{25}$ (the cap points, not the dips). The resulting
function $W'$, an infimum over plays defined below, is the witness.

Two facts make $W$ nearly admissible at $\tfrac25$. First, its peak is low. Take an interior pair
$x, y$ with at most one dip among them. The right side of the upper inequality
$h(z) \le 1 + t h(x) + q h(y)$ is then at least $1 + t \cdot \tfrac75 + q \cdot 1 = 2 + t^2 = 2.16$,
which exceeds $V \approx 2.083$. Such pairs therefore cannot violate the upper inequality, and only pairs
of dips remain.
Second, pairs of dips fail in exactly two places. The dips combine to
$z = 2tq = \tfrac{12}{25}$ and to $z = t^2 + q^2 = \tfrac{13}{25}$. There the upper inequality asks
for $h(z) \le 1 + t + q = 2$, and $W$ exceeds $2.013$ at both points. We let plays stop at those two
points at cost $2$. The proof below shows that the caps break nothing else.

\begin{sloppypar}
The same argument fails at $\tfrac14$ and $\tfrac15$, because the first fact fails there. At
$\tfrac14$ the peak is $\tfrac{174484}{65455} \approx 2.666 > 2 + \tfrac{1}{16}$. At $\tfrac15$ the peak is at least
$2 \times 1.5538 > 2 + \tfrac1{25}$, by a 105-knot continuous witness checked in the same way as the
99-knot one (supplementary file \texttt{p34\_routeQ\_check\_cont\_t1-5.py}). Case~3 of
the proof below then fails, and nothing guarantees that optional stops at finitely many points repair it. At
$\tfrac14$ the witness of Section~\ref{sec:lower} is built by linear programming instead; at
$\tfrac15$ both constants are open.
\end{sloppypar}

\paragraph{The witness.} A \emph{play} from $z \in (0,1)$ applies legal policies one after another.
It stops on reaching $0$ or $1$. It may also stop on reaching a \emph{cap point}, $\tfrac{12}{25}$ or
$\tfrac{13}{25}$, paying there twice its current multiplier. A play that
applies the word $w$ and then stops costs $A_w$ of \eqref{eq:word} if it stops at $0$ or $1$, and $A_w + 2\rho_w$ if it stops at a cap
point; a play that stops at once, at a cap point, costs $2$. A play that never stops costs the full series $1 + c_1 + c_1c_2 + \cdots$, which converges because every
multiplier is at most $q$, and it enters the infimum like any other play. Let $W'(z)$ be the infimum of the
costs of plays from $z$, and set $W'(0) = W'(1) = 0$. Some policy is legal at every point, and an
endless play costs at most $1/(1-q) = \tfrac52$, so $0 \le W' \le \tfrac52$. So $W'$ is bounded. It is
discontinuous, since it drops to $1$ at the dips, hence not affine, so $\Def(W') > 0$ and $W'$
belongs to the class of \eqref{eq:constant}. The bound $\Def(W') \le 1$ is proved below.
The facts below hold for $z \in (0,1)$; each has a one-line reason or an exact finite check.
\begin{enumerate}
\item[(F1)] \emph{Policy inequalities.} $W'(z) \le 1 + c_P\, W'(\varphi_P(z))$ for every policy P
legal at $z$: put P in front of any play from $\varphi_P(z)$.
\item[(F2)] \emph{Height at most $V$.} Reflection maps plays to plays, exchanging A with D, B with C
and the two cap points, so $W'(1-z) = W'(z)$. The upper half of the proof of Lemma~\ref{lem:contraction} uses only that $W'$ is bounded,
(F1) and this symmetry, not the admissibility of $W'$, which is proved below; so Table~\ref{tab:cover25} gives $W' \le V$.
\item[(F3)] \emph{Dips.} $W'(\tfrac25) = W'(\tfrac35) = 1$: policy A takes $\tfrac25$ to $1$, policy
B takes $\tfrac35$ to $1$, and every play costs at least $1$.
\item[(F4)] \emph{Floor.} $W'(z) \ge \tfrac75$ for $z \ne \tfrac25, \tfrac35$. No policy takes such
a $z$ to an endpoint, so a play pays $1$ for its first step and at least $t \cdot 1$ for the rest,
or $2$ if it stops at a cap.
\item[(F5)] \emph{Caps.} $W'(\tfrac{12}{25}) \le 2$ and $W'(\tfrac{13}{25}) \le 2$, by stopping at once.
\item[(F6)] \emph{Splitting a dip.} If $t x + q y = \tfrac25$ or $t x + q y = \tfrac35$, then
$t W'(x) + q W'(y) \le 2$. Take $tx + qy = \tfrac25$. Then $x \le \tfrac25$ or $y \le \tfrac25$. If
$x \le \tfrac25$, policy A gives $W'(x) \le 1 + tV$ by (F1) and (F2), and $W'(y) \le V$, so the left side is at most
$t(1 + tV) + qV = 0.4 + 0.76\,V \approx 1.983$. If $y \le \tfrac25$, the same bound on $W'(y)$ gives at most
$tV + q(1 + tV) = 0.6 + 0.64\,V \approx 1.933$. Both are at most $2$; the first needs exactly
$V \le \tfrac{40}{19} \approx 2.105$. The case $\tfrac35$ is the mirror image, with policy D. Appendix~\ref{app:ramp}
uses the same split for the ramped function in \eqref{eq:rampsplit}.
\item[(F7)] \emph{Height at least $V$.} $W'(z_0) \ge V$. Twelve finite trees, one rooted at each
orbit point and 72 branching nodes in all, show that every play from each orbit point costs at least the value
the orbit assigns it: $v_0 = V$ at $z_0$ and $v_i = 1 + c_i v_{i+1}$ around the word CACAAABDADAA, as in Section~\ref{sec:orbit}. Each node branches on every policy legal there, so the trees cover every play, endless ones included. Their leaves are endpoints, interior points where $W' \ge 1$, or orbit points again;
the last kind closes by the contraction argument of Lemma~\ref{lem:contraction}. No node of the trees
is a cap point, so the optional stop never enters.
\end{enumerate}
\begin{sloppypar}\noindent
Fact (F7), the cover and (F6) are finite exact checks, all in the supplementary file
\texttt{p34\_routeQ\_check\_bounded\_t2-5.py}. Its controls fail as they must: the cover fails
when $V$ is lowered by $10^{-6}$, the trees fail when $V$ is raised by $10^{-6}$, and the (F6) check fails when
its threshold $2$ is lowered to $1.93$.
\end{sloppypar}

\paragraph{Proof of Theorem~\ref{thm:twofifths}, bounded half.} Write $h = W'$, $z = tx + qy$ and
$\Delta = h(z) - t h(x) - q h(y)$. Admissibility asks for $|\Delta| \le 1$ at every pair. The cases
below exhaust $[0,1]^2$, and each is sufficient for its side of the bound.
\begin{enumerate}
\item \emph{Both $x$ and $y$ are endpoints.} Then $z \in \{0, t, q, 1\}$ and $\Delta = h(z)$ is $0$
or $1$, by (F3).
\item \emph{Exactly one is an endpoint.} The upper side $\Delta \le 1$ is a policy inequality (F1).
For the lower side, $t h(x) + q h(y) - 1 \le qV - 1 < 0.25$, and $h(z) \ge 1$ because $z$ is interior.
\item \emph{Both interior, upper side.} If at most one of $x, y$ is a dip, then by (F4)
$1 + t h(x) + q h(y)$ is at least $2.4$, $2 + t^2 = 2.16$ or $2 + tq = 2.24$, each at least $V \ge h(z)$.
If both are dips, the right side is $1 + t + q = 2$ and $z \in \{\tfrac25, \tfrac{12}{25},
\tfrac{13}{25}, \tfrac35\}$, where $h(z) \le 2$ by (F3) and (F5).
\item \emph{Both interior, lower side.} Now $t h(x) + q h(y) - 1 \le V - 1 \approx 1.083$. If $z$ is not a
dip, $h(z) \ge \tfrac75$ by (F4). If $z$ is a dip, $h(z) = 1$, and the requirement
$t h(x) + q h(y) \le 2$ is (F6).
\end{enumerate}
So $W'$ is admissible, vanishes at both endpoints, and has $\sup W' = V$ by (F2) and (F7).
Proposition~\ref{prop:quotient} gives $C_b(\tfrac25) \ge V/2$, and with the upper bound
$C_b(\tfrac25) = V/2 = 254269730/244126801$. The reflection identity gives the same value at
$\tfrac35$. This proves the bounded half.

The caps are needed. Without them $W(\tfrac{12}{25}) > 2.0132$, an exact bound certified by a
finite tree of plays (supplementary file \texttt{p34\_note\_checks\_printed.py}), so the uncapped Bellman function
misses the defect bound by more than $0.013$ at $(x, y) = (\tfrac35, \tfrac25)$. The witness is $W'$, not $W$.

\paragraph{Continuous functions: ramping the drops.} The witness $W'$ jumps from $1$ at each dip to at least $\tfrac75$
beside it. A continuous admissible function has to climb out of the dips instead, and the question is whether a steep climb
costs any height. It costs none. Fix a slope $s > 0$, write $d_{01}(z)$ for the distance from $z$ to $\{0,1\}$ and
$d_{\mathrm{cap}}(z)$ for the distance to the nearer cap point, and let $H_s$ be the bounded function on $[0,1]$ with
\begin{equation}\label{eq:ramp}
H_s(z) = \min\Bigl( s\,d_{01}(z),\ \ 2 + s\,d_{\mathrm{cap}}(z),\ \min_{P \text{ legal at } z} \bigl[ 1 + c_P\, H_s\bigl(\varphi_P(z)\bigr) \bigr] \Bigr).
\end{equation}
In words, $H_s$ is the Bellman function $W'$ with ramps added: a play may now stop anywhere, paying $s$ times its distance
from an endpoint, or near a cap point, paying $2$ plus $s$ times its distance from that point, each price scaled by the
play's current multiplier. Equation \eqref{eq:ramp} has exactly one bounded solution, because its right side shrinks
differences between two candidate functions by the factor $q$. The proof rests on three observations. Each policy map stretches
distances by $1/c_P$ while its value is multiplied by $c_P$, so slopes pass through the recursion unchanged and $H_s$ is
$s$-Lipschitz, hence continuous. A Lipschitz function inherits each policy inequality from an endpoint to a neighbourhood
of that endpoint, and that inherited inequality replaces the jump in the case analysis above. And away from the endpoints $H_s$ is at
least $\tfrac75$, except in V-shaped wells of slope $s$ around the dips, and two wells combine exactly where two dips did,
at the four points $\tfrac25$, $\tfrac{12}{25}$, $\tfrac{13}{25}$ and $\tfrac35$. Together these give $\Def(H_s) \le 1$
at every slope $s$ (Theorem~\ref{thm:rampadm}). For the height, the twelve trees of (F7) are run again with the two new
stop options at every node. In exact arithmetic they close at $s = 183$, so $H_{183}(z_0) = V$
(Proposition~\ref{prop:rampheight}).

\paragraph{Proof of Theorem~\ref{thm:twofifths}, continuous half.} The function $H_{183}$ is continuous, vanishes at $0$
and $1$, and has $\Def(H_{183}) \le 1$ and $H_{183}(z_0) = V$ (Appendix~\ref{app:ramp}). It is not affine, so its defect is
positive, and the triple $(0, z_0, 1)$ in Lemma~\ref{lem:three} gives $\E(H_{183}) \ge V/2$. Hence
$C_{\mathrm{cont}}(\tfrac25) \ge V/2 = C_b(\tfrac25) \ge C_{\mathrm{cont}}(\tfrac25)$, and $H_{183}$ attains the supremum,
which forces $\Def(H_{183}) = 1$ and $\E(H_{183}) = V/2$. The reflection identity gives the same at $\tfrac35$. \qed

The slope $183$ is close to the least this family allows. At $s = 182$ one explicit play from $z_0$, the word BDCADC
followed by a ramp stop, already costs less than $V - 9 \times 10^{-5}$, and $H_s$ increases with $s$. So $H_s(z_0) = V$
fails for every $s \le 182$, and Proposition~\ref{prop:rampheight} shows that it holds exactly when $s \ge s_* = \tfrac{70398462240}{384904741} \approx 182.9$. The play BDCADC also bounds the slope of every admissible function with this peak. If $h$ vanishes at $0$ and $1$, is $L$-Lipschitz and has $h(z_0) = V$, then the bound $h(u) \le Lu$ at the end $u$ of that play forces $L \ge s_*$. The function $H_{s_*}$ meets this bound, so $s_*$ is the least Lipschitz constant of an admissible function with this peak at $z_0$. The note does not settle whether an extremal function with its peak elsewhere can have a smaller Lipschitz constant.

\begin{remark}[a second route to the equality]
A shorter argument gives $C_{\mathrm{cont}}(\tfrac25) = C_b(\tfrac25)$ without showing that the supremum is attained. Let
$F_0$ equal $V$ on $(0,1)$, except $1$ at the dips and $2$ at the cap points, and $0$ at the endpoints, and
iterate $F \mapsto \min\bigl(F_0, \min_P [1 + c_P F(\varphi_P)]\bigr)$, with $P$ running over the policies legal at each point.
As in the proof of Lemma~\ref{lem:ramplip}, this map is a contraction of modulus $q$, so the iterates converge to its only
bounded fixed point $B$. That limit is the extremal one-sided function of \cite{dhr2006} for the weight pair
$(\tfrac25,\tfrac35)$, and it is $W'$. Indeed $W'$ lies below $F_0$ and obeys the policy recursion with its stops, so it is a fixed point.
Every member $h$ of their class lies below $F_0$: at the dips by one policy step, at the cap points by the upper inequality for the pairs $(\tfrac35, \tfrac25)$ and $(\tfrac25, \tfrac35)$, which gives at most $1 + \tfrac25 + \tfrac35 = 2$, and elsewhere by the upper half of Lemma~\ref{lem:contraction}. The upper inequality also puts $h$ below its image under the map above, and that map is increasing, so $h$ lies below every iterate and hence below $B$. The upper sides of cases 1--3 above make $W'$ a member. Hence $B$ is lower semicontinuous, so it can only jump downward \cite[Theorem~2.4 and Proposition~2.6]{dhr2006}. It
satisfies $\Def(B) \le 1$ by a case analysis that reduces to five scalar inequalities in $V$, the tightest being
$V \le \tfrac{40}{19}$, and has supremum $V$. Its Lipschitz smoothings $B_L(z) = \inf_u \bigl[ B(u) + L|z-u| \bigr]$ are
$L$-Lipschitz, do not increase the defect at any fixed weight (on $[0,1]$ the lower side needs one
step: split $u - z$ as $ta + qb$ with $a, b$ of one sign and $x + a, y + b \in [0,1]$, possible because
$|u - z|$ is at most the distance from $z$ to the end of $[0,1]$ that $u$ lies toward), and tend to $B$ at every point as $L \to \infty$, because $B$
is lower semicontinuous. So $\sup B_L / 2 \to V/2$. The ramp construction above adds an explicit continuous extremal
function. The same smoothing gives
$C_{\mathrm{cont}}(t) = C_b(t)$ at any weight where the extremal function of \cite{dhr2006} also
satisfies the lower inequality. At $\tfrac25$ the case analysis above is that check. Section~\ref{sec:family} reaches the
same equality at $\tfrac37$, $\tfrac49$, $\tfrac5{11}$ and $\tfrac6{13}$ by smoothing the capped Bellman function of each weight, and Proposition~\ref{prop:interval} reaches it at every weight from $1 - 1/\sqrt2$ to $1/\sqrt2$. At $\tfrac15$ the peak exceeds $2 + t^2$ and the case analysis fails.
\end{remark}

\section{\texorpdfstring{The family $t = k/(2k+1)$}{The family t = k/(2k+1)}}\label{sec:family}

The weights $k/(2k+1)$, for $k = 1, 2, \dots$, approach $\tfrac12$ from below: $\tfrac13$, $\tfrac25$, $\tfrac37$, $\tfrac49$,
$\tfrac5{11}$, $\tfrac6{13}$. The proof of Theorem~\ref{thm:twofifths} uses the value of the weight only through a few
scalar inequalities, so it carries over to most of them. This section states that template. Table~\ref{tab:family}, in
Section~\ref{sec:results}, gives the constant at the first six weights of the family.

For a weight $t < \tfrac12$, with $q = 1 - t$, define the policies A--D, plays, the Bellman function $W$ (the infimum of
play costs) and the capped function $W'$ exactly as in Section~\ref{sec:twofifths}. The dips are now $t$ and $q$, and
the cap points are $2tq$ and $t^2 + q^2$, the two points where a pair of dips combines. Define the ramp function $H_s$
by \eqref{eq:ramp} with these dips and caps.

\begin{proposition}[template]\label{prop:template}
Let $0 < t < \tfrac12$, $q = 1 - t$, and let $V \ge \sup W$. Suppose that
\textup{(i)} $V \le 2 + t^2$, \textup{(ii)} $t(1 + tV) + qV \le 2$ and $tV + q(1 + tV) \le 2$, and
\textup{(iii)} $W'(z_0) \ge V$ at some point $z_0$. Then $\Def_t(W') \le 1$ and $C_b(t) = C_b(1-t) = V/2$. Moreover $C_{\mathrm{cont}}(t) = C_b(t)$, and if $H_s(z_0) \ge V$ for some $s > 0$, a continuous function attains the continuous supremum.
\end{proposition}

\begin{proof}
Facts (F1) and (F3)--(F5) of Section~\ref{sec:twofifths} hold at weight $t$, with dips $t$ and $q$, floor $1 + t$ and
caps $2tq$ and $t^2 + q^2$; their one-line reasons never use $t = \tfrac25$. (F2) holds because $W' \le W \le V$. (F6)
holds by a two-piece split. Take $tx + qy = t$. If $x \le t$, policy A gives $W'(x) \le 1 + tV$, and $W'(y) \le V$. If
$x \ge t$, then $y \le t$ and $W'(y) \le 1 + tV$. The two resulting sums are the left sides of (ii). The case
$tx + qy = q$ is the mirror image. The four cases of the bounded half then go through line by line. In case~3, a pair with at most one
dip has $1 + tW'(x) + qW'(y) \ge 2 + t^2 \ge V$, which is (i). Case~2 needs $qV - 1 \le 1$ and case~4 needs
$V - 1 \le 1 + t$; both follow from (i). So $W'$ is admissible, and with (iii) Proposition~\ref{prop:quotient} gives
$C_b(t) \ge V/2$. Iterating the policy inequalities along any play shows $h \le W$ for every admissible $h$, and
$-h$ is admissible too, so $|h| \le W \le V$; this gives the reverse inequality.

For the continuous half, smooth $W'$ as in the Remark: $B_L(z) = \inf_u [W'(u) + L|z - u|]$ is $L$-Lipschitz, vanishes at $0$ and $1$, and still has defect at most $1$. The function $W'$ is lower semicontinuous. That function is the uniform limit of the iterates from $0$ of its capped recursion, and each iterate is the minimum of finitely many lower semicontinuous terms, since each policy term is finite only on a closed interval and each stop only at an endpoint or a cap point. So $B_L(z_0)$ rises to $W'(z_0) = V$ as $L \to \infty$, and the triple $(0, z_0, 1)$ in Lemma~\ref{lem:three} gives $C_{\mathrm{cont}}(t) \ge V/2$. For attainment, the proof of Lemma~\ref{lem:ramplip} uses only that each policy map has slope $1/c_P$ and
that the spliced policy terms meet with value $1$ at the dips. So it shows at weight $t$ that $H_s$ is $s$-Lipschitz,
and $H_s \le W'$ because \eqref{eq:ramp} only adds stops. Hence $W'(u) \ge H_s(u) \ge V - s|u - z_0|$, so
$B_L(z_0) = V$ for $L \ge s$. The triple $(0, z_0, 1)$ in Lemma~\ref{lem:three} finishes as in
Section~\ref{sec:twofifths}.
\end{proof}

The conditions are sufficient, not necessary. At $\tfrac14$ and $\tfrac13$ condition (i) fails, and the constant comes
from a piecewise-linear witness instead (Sections~\ref{sec:lower} and~\ref{sec:third}).

The template needs a computed peak $V$. On a band of weights around $\tfrac12$ a bound on the peak suffices.

\begin{proposition}[an interval of equality]\label{prop:interval}
If $1 - 1/\sqrt2 \le t \le 1/\sqrt2$, then $C_{\mathrm{cont}}(t) = C_b(t)$. Both equal half the supremum of the
extremal one-sided function of \cite{dhr2006} for the weight pair $(t, 1-t)$.
\end{proposition}

In words: for these weights, allowing discontinuous functions does not raise the constant. The interval contains
$\tfrac13$, $\tfrac25$ and the other weights of Table~\ref{tab:family} except $\tfrac14$, and it does not reach
$\tfrac15$. The condition is sufficient, not necessary: Theorem~\ref{thm:main} proves the same equality at $\tfrac14$
with an explicit witness. For the proof, in Appendix~\ref{app:interval}, we run the case analysis of the Remark in
Section~\ref{sec:twofifths} on that extremal function, with the cheap-run bound of Section~\ref{sec:near} in place of a
computed peak. The threshold $1 - 1/\sqrt2 \approx 0.293$ is the least weight at which the word CA is legal on the
whole left half of the band.

\paragraph{Reading the table.} Figure~\ref{fig:family} plots the excess $C_b(t) - 1$ at every weight the note
settles. The excess shrinks by a factor of about $400$ from $\tfrac14$ to $\tfrac6{13}$, but not monotonically: it is
larger at $\tfrac49$ than at $\tfrac37$. At $\tfrac37$ every point in the band has a route with three cheap steps after
its first expensive step, and at $\tfrac49$ the guarantee falls to two. The bounds of Lemma~\ref{lem:cheaprun} and
Theorem~\ref{thm:strict} then separate the constants: $C_b(\tfrac49) \ge \tfrac{737}{729} > \tfrac{4613}{4586} \ge C_b(\tfrac37)$.
At $\tfrac49$ the constant is
\[
C_b(\tfrac49) = \frac{58802390513958954094995617}{58149736959059594579350169} = 1.01122367166267\ldots
\]
The peak is attained at a point $z_{4/9}$ that is not on a cycle: three steps BDD carry it to a point of a cycle of
27 steps. Every point from which some play reaches a cap point has, in lowest terms, a power of $3$ as denominator,
and $z_{4/9}$ does not, so $W'(z_{4/9}) = W(z_{4/9})$ and condition (iii) holds. Proposition~\ref{prop:template} also gives $C_{\mathrm{cont}}(\tfrac49) = C_b(\tfrac49)$, and so does
Proposition~\ref{prop:interval}, since $\tfrac49 > 1 - 1/\sqrt2$. A continuous function attains the constant: two
independently written exact programs check that the ramp function $H_{5823}$ reaches $V$ at $z_{4/9}$ (ancillary
files). The attaining function is the smoothing $B_L$ of $W'$ with $L \ge 5823$ (Proposition~\ref{prop:template}), so
attainment at $\tfrac49$ is computer-assisted.

At $\tfrac13$, $\tfrac37$, $\tfrac5{11}$ and $\tfrac6{13}$ the extremal cycle, read on $[0, \tfrac12]$ through the
symmetry $W(1-z) = W(z)$, is one letter C followed by $m$ letters A, with $m = 1, 3, 4, 5$. Such a cycle has
$A_w = 2 - t^m$ and $\rho_w = (1-t)t^m$, so
\[
C_b(t) = \frac{2 - t^m}{2\bigl(1 - (1-t)t^m\bigr)} ,
\]
and the four entries agree with this formula. At $\tfrac25$ and $\tfrac49$ the extremal object has a different form.
Section~\ref{sec:near} shows that a cycle of this form can give the constant only with $m \ge m_g(t)$, an integer
computed from $t$ alone, and at these four weights $m = m_g(t)$. Section~\ref{sec:near} settles only in part which
form occurs at a given weight.

\section{Near the symmetric weight: two bounds and when the upper one is reached}\label{sec:near}

The table suggests that $C_b(t)$ tends to $1$ as $t$ approaches $\tfrac12$. This section proves it with an explicit
upper bound on the excess. It then asks when the general bound behind that upper bound is attained. Throughout, $0 < t < \tfrac12$; the weight
$1 - t$ gives the same constant. The policies A--D, plays, the Bellman function $W$ and the formula \eqref{eq:word} are
those of Sections~\ref{sec:upper} and~\ref{sec:family}, read at weight $t$.

The idea is a split of the policies into two kinds. Inside the open \emph{band} $(t, 1-t)$ only B and C are legal, and
each keeps the fraction $1 - t$ of the unknown value; call them \emph{expensive}. Outside the band the \emph{cheap}
policies A (on $[0,t]$) and D (on $[1-t,1]$) are legal, and they keep only the fraction $t$. A good chain from a point
near $\tfrac12$ therefore takes one expensive step and then as many cheap steps as it can before it falls back into the
band. That run of cheap steps is the cycle C A$^m$ of Section~\ref{sec:family}, and the longest run that every point can
afford fixes an upper bound at every weight.

\paragraph{Cheap runs.} For a point $u$ outside the open band the cheap policy is unique: A if $u \le t$, D if
$u \ge 1-t$. Call the points $u, \varphi(u), \varphi^2(u), \dots$ so produced the \emph{cheap orbit} of $u$, and let
$S_j$ be the set of $u \in [0,1]$ whose first $j$ cheap-orbit points $u, \dots, \varphi^{j-1}(u)$ all lie in
$[0,t] \cup [1-t,1]$ ($S_0 = [0,1]$). Each $S_j$ is a finite union of closed intervals, symmetric under $u \mapsto 1-u$.
The \emph{depth} $n(u) = \sup\{j : u \in S_j\}$ counts the cheap steps available before the orbit enters the band. Let
\[
m_g(t) = \max\bigl\{ j : \text{every } z \in [t, 1-t] \text{ has } Cz \in S_j \text{ or } Bz \in S_j \bigr\},
\]
where $Cz = (z-t)/(1-t)$ and $Bz = z/(1-t)$ are the points that C and B produce. It is finite, because $S_j$ has
length $(2t)^j \to 0$. For $m \ge 0$ put
\[
V_m = \frac{2 - t^m}{1 - (1-t)t^m},
\]
the value $A_w/(1 - \rho_w)$ of the cycle C A$^m$. Since $V_m - 2 = (1-2t)t^m/\bigl(1 - (1-t)t^m\bigr)$, the values
$V_m$ exceed $2$ and decrease in $m$.

\begin{lemma}[cheap-run bound]\label{lem:cheaprun}
For every $t \in (0, \tfrac12)$, every admissible $h$ satisfies $\|h\|_\infty \le V_{m_g(t)}$, so
$C_b(t) \le V_{m_g(t)}/2$. Also $\sup W \le V_{m_g(t)}$.
\end{lemma}

\begin{proof}
Put $m = m_g(t)$ and $V = V_m$, and apply Lemma~\ref{lem:contraction}. A point $z \in [0,t]$ takes the word A, with
$1 + tV \le V$ because $V > 2 > 1/(1-t)$. A point $z \in [t, \tfrac12]$ has, by the definition of $m$, a letter
$L \in \{\mathrm{B}, \mathrm{C}\}$, legal at $z$, with $Lz \in S_m$, so $L$ followed by the $m$ cheap letters of the
orbit of $Lz$ is a legal word. It has $A_w = 1 + (1-t)(1 + t + \dots + t^{m-1}) = 2 - t^m$ and $\rho_w = (1-t)t^m$, and
$A_w + \rho_w V \le V$ holds exactly when $V \ge V_m$. Every $\rho_w$ is at most $1 - t$. The function $W$ is bounded,
symmetric and satisfies the same policy inequalities (Section~\ref{sec:twofifths}, (F1)--(F2)), so the proof of
Lemma~\ref{lem:contraction} applies to it unchanged.
\end{proof}

The cheap-run bound yields a quadratic upper bound on the excess. Write $\varepsilon = |t - \tfrac12|$ for the distance
from the symmetric weight.

\begin{theorem}[lower bound and quadratic upper bound]\label{thm:cbone}
For every $t \in (0,1)$, $M^\ast \ge 2$, hence $C_b(t) \ge 1$. At the symmetric weight, $C_b(\tfrac12) = 1$. For
$t \in (\tfrac14, \tfrac34)$,
\[
1 \le C_b(t) \le 1 + \frac{\varepsilon^2}{(\tfrac12 + \varepsilon)(\tfrac12 - 2\varepsilon)} .
\]
So $C_b(t) \to 1 = C_b(\tfrac12)$ as $t \to \tfrac12$: the constant is continuous at the symmetric weight.
\end{theorem}

In words: no weight does better than the factor $1$, and near $\tfrac12$ the excess over $1$ is at most of the order of
the squared distance to $\tfrac12$. The note does not prove a matching lower bound of that order. The value $C_b(\tfrac12) = 1$ is known: it is Theorem~1 of Boros, Páles and
Volkmann \cite{borospalesvolkmann2000}, and the Example that closes their paper shows that the factor $1$ cannot be
lowered; the proof below is self-contained. For $t < \tfrac12$ the right side is $1 + \varepsilon^2/\bigl((1-t)(2t - \tfrac12)\bigr)$,
since $1 - t = \tfrac12 + \varepsilon$ and $2t - \tfrac12 = \tfrac12 - 2\varepsilon$; for $t > \tfrac12$ it is the same
expression at $1 - t$. At $\tfrac25$ and $\tfrac35$ the bound is $1.0556$ against the proved value $1.0415$, and at
$\tfrac6{13}$ and $\tfrac7{13}$ it is $1.0065$ against $1.0008$. The bound holds at all twelve weights of
Table~\ref{tab:family} in $(\tfrac14, \tfrac34)$, checked in exact arithmetic.

\begin{proof}
\emph{Upper bound.} Let $t \in (\tfrac14, \tfrac12)$; the case $t > \tfrac12$ follows from $C_b(t) = C_b(1-t)$. Put
$q_{\max} = C(\tfrac12) = \varepsilon/(1-t)$ and $m^\ast = \max\{j : t^j \ge q_{\max}\}$. Every $z \in [t, \tfrac12]$
has $Cz \in [0, q_{\max}] \subseteq [0, t^{m^\ast}] \subseteq S_{m^\ast}$, and the mirror statement holds on
$[\tfrac12, 1-t]$, so $m_g(t) \ge m^\ast$. Lemma~\ref{lem:cheaprun} and the monotonicity of $V_m$ give
\[
C_b(t) - 1 \le \frac{V_{m^\ast}}{2} - 1 = \frac{\varepsilon\, t^{m^\ast}}{1 - (1-t)t^{m^\ast}} .
\]
By the choice of $m^\ast$, $t^{m^\ast + 1} < q_{\max}$, so $t^{m^\ast} < \varepsilon/(t(1-t))$; the numerator is below
$\varepsilon^2/(t(1-t))$ and the denominator above $1 - \varepsilon/t = (2t - \tfrac12)/t > 0$. This is the stated bound.

\emph{Lower bound.} Let $t \le \tfrac12$. For $z \in [0,1]$ let $\Gamma(z)$ be the infimum of $A_w + 2\rho_w$ over the
finite legal words $w$ from $z$, the empty word counting $2$. Then $1 \le \Gamma \le 2$, and $\Gamma(z) \le 1 + c\,\Gamma(Pz)$
for every policy P legal at $z$ with multiplier $c$ (put P in front of a word from $Pz$). Write
$\Delta(w) = A_w + 2\rho_w - 2$, so $\Delta(\text{empty}) = 0$ and $\Delta(Pw') = c\,\Delta(w') + 2c - 1$. With
$L^\ast = (2t-1)/(1-t) \le 0$, induction on the length gives $\Delta(w) \ge L^\ast$ for every word: a cheap step maps
$L^\ast$ to $tL^\ast + 2t - 1 = L^\ast$, an expensive step to $(1-t)L^\ast + 1 - 2t = 0$. So a word that starts with an
expensive letter has $\Delta \ge 0$. From a point of the band only B and C are legal, so $\Gamma = 2$ on $(t, 1-t)$; at
$t = \tfrac12$, $L^\ast = 0$ and $\Gamma = 2$ on all of $[0,1]$.

Let $K = \mathbb{Q}(t) \cap [0,1]$, a countable set containing $0$, $1$, $t$ and $1-t$, and put $f(0) = f(1) = 0$,
$f = 1$ on $K \cap (0,1)$ and $f = \Gamma$ off $K$. Since $t, 1-t \in \mathbb{Q}(t)$, if two of $x$, $y$,
$z = tx + (1-t)y$ lie in $K$ so does the third. So the defect $f(z) - tf(x) - (1-t)f(y)$ falls into one of seven cases.
None in $K$: the values lie in $[1,2]$ and the defect in $[-1,1]$. Only $z$ in $K$: it is $1 - tf(x) - (1-t)f(y) \in [-1,0]$.
Only an interior $x$ in $K$: it lies in $[t-1, 1]$; only an interior $y$ in $K$: in $[-t, 1]$. Only $x \in \{0,1\}$ in
$K$: then $y = Bz$ or $y = Cz$, and $\Gamma(z) - (1-t)\Gamma(y)$ lies in $[2t-1, 1]$ by the policy inequality for B or C.
Only $y \in \{0,1\}$ in $K$: likewise with A or D, in $[1-2t, 1]$. All three in $K$: the values lie in $[0,1]$. So
$\Def_t(f) \le 1$, and $f$ is admissible. Its supremum is $2$, attained at every point of the band outside $K$ when
$t < \tfrac12$ (the band is uncountable), and at every irrational point when $t = \tfrac12$. So $M^\ast \ge 2$, and
Proposition~\ref{prop:quotient} gives $C_b(t) \ge 1$; for $t > \tfrac12$ use $C_b(t) = C_b(1-t)$.

\emph{The symmetric weight.} At $t = \tfrac12$ every $z \in [0, \tfrac12]$ has the legal word A, with $A_w = 1$ and
$\rho_w = \tfrac12$, and $1 + \tfrac12 V \le V$ for $V = 2$. Lemma~\ref{lem:contraction} gives $M^\ast \le 2$, so
$C_b(\tfrac12) = 1$.
\end{proof}

The witness $f$ is discontinuous, so the theorem bounds $C_b$, not $C_{\mathrm{cont}}$. It is constant on $K \cap (0,1)$ and reaches only $2$. The extremal functions of Table~\ref{tab:family} are not constant on $K \cap (0,1)$: each reaches its peak
$V > 2$ at a rational point, which lies in $K$, while policy A gives every admissible $h$ the value
$h(t) \le 1 + t\,h(1) = 1$ at the point $t \in K$. The note does not settle whether some function that is constant on $K \cap (0,1)$ can
rise above $2$.

A continuous witness shows that the constant exceeds $1$ at every weight other than $\tfrac12$.

\begin{theorem}[only equal weights reach the factor $1$]\label{thm:strict}
For $0 < t < \tfrac12$, with $m = m_g(t)$,
\[
C_b(t) \ge C_{\mathrm{cont}}(t) \ge \tfrac12 \min\bigl\{ 2 + t^2,\ V_1,\ 2 + (1-2t)\,t^{m} \bigr\} > 1 ,
\]
and the same bound holds at the weight $1 - t$. At $\tfrac12$ both constants equal $1$ (Theorem~\ref{thm:cbone} and
Proposition~\ref{prop:interval}), so $\tfrac12$ is the only weight at which either constant equals $1$.
\end{theorem}

In words: every unequal pair of ear weights does strictly worse than equal ears, for bounded and for continuous
functions. The bound is explicit. At $\tfrac49$ it gives $1.01097$, against the exact $1.01122$, and at $\tfrac25$
it gives $1.04$, against $1.04155$. For the proof, in Appendix~\ref{app:strict}, we run the play argument of the lower
bound above from a point of the gap set of Definition~\ref{def:gap}, where no play can reach a stop of cost $2$.

\paragraph{When the cheap-run bound is reached.} The cycle C A$^m$ attains the bound of Lemma~\ref{lem:cheaprun} at
$\tfrac13$, $\tfrac37$, $\tfrac5{11}$ and $\tfrac6{13}$, with $m = m_g(t) = 1, 3, 4, 5$, and falls short at $\tfrac14$,
$\tfrac25$ and $\tfrac49$. The points that cannot afford one more cheap step decide whether the cheap-run bound is reached. Put
$m = m_g(t)$ and write $\mathrm{fold}(y) = \min(y, 1-y)$.

\begin{definition}[gap set and return maps]\label{def:gap}
The \emph{gap set} is
\[
J = \bigl\{ z \in (t, \tfrac12] : Cz \notin S_{m+1} \text{ and } Bz \notin S_{m+1} \bigr\},
\]
the points from which both expensive steps fall back into the band within $m$ cheap steps. It is open relative to
$(t, \tfrac12]$, because each $S_j$ is closed; it is a nonempty finite union of intervals, and it may contain $\tfrac12$.
On each connected component $I$ of $J$ the depths $(n_C, n_B) = (n(Cz), n(Bz))$ and the cheap letters used are constant,
because the conditions defining them are open, and $\max(n_C, n_B) = m$. A branch $L \in \{\mathrm{B}, \mathrm{C}\}$ is
\emph{full-depth} on $I$ if $n_L = m$; the component is \emph{symmetric} if both branches are. The \emph{return map} of a
full-depth branch, $R_{I,L}(z) = \mathrm{fold}\bigl(\varphi^m(Lz)\bigr)$, applies $L$, the $m$ cheap letters and the
reflection back to $[0, \tfrac12]$. The inner map $z \mapsto \varphi^m(Lz)$ is affine and increasing on $I$, with
slope $1/\bigl((1-t)t^m\bigr) > 1$. After the fold, $R_{I,L}$ is either affine on $I$ or a tent: two affine pieces with
slopes $\pm 1/\bigl((1-t)t^m\bigr)$ that meet at the value $\tfrac12$. At $t = \tfrac3{10}$, for instance, C followed
by A maps the component $(0.363, 0.447)$ onto the open band $(t, 1-t)$, so its return map is a tent. In both cases
$R_{I,L}$ extends by continuity to the closure $\bar I$.
\end{definition}

A fixed point of a return map is a point of the cycle C A$^m$ type, read through the symmetry: one expensive step, $m$
cheap steps, and back to the start. The data at every weight we decided fit one rule.

\begin{conjecture}[cheap-run rule]\label{conj:d2}
Let $t$ be rational. Then $\sup W = V_m$ if and only if some component $I$ of $J$ with $n_C \ne n_B$ contains, in $I$ itself and not on its
boundary, a fixed point of its full-depth return map. Otherwise $\sup W < V_m$.
\end{conjecture}

Since $M^\ast \le \sup W$, the strict half of the rule also gives $C_b(t) < V_m/2$. At rational weights the boundary
plays no role.

\begin{lemma}[no boundary fixed points]\label{lem:boundary}
Let $t = a/d$ in lowest terms. No fixed point of a full-depth return map $R_{I,L}$ lies in $\bar I \setminus I$.
So in Conjecture~\ref{conj:d2} the closed component $\bar I$ may replace $I$ without changing the rule.
\end{lemma}

\begin{proof}
Let $e \in (t, \tfrac12)$ be a boundary point of $J$. Some branch $L$ has $Le \in S_{m+1}$, while points of $J$ near $e$
have $n_L \le m$. Passing to a sequence in $J$ with constant depth $k \le m$ and constant letters, the limit of the
$k$-th cheap point lies in the closed band, and it is the true $k$-th cheap point of $Le$, which lies outside the open
band. So the cheap orbit of $Le$ meets $t$ or $1-t$. The inverse policy maps $u \mapsto tu$, $(1-t)u$, $t + (1-t)u$,
$1 - t + tu$ preserve $\mathbb{Z}[1/d]$, so $e \in \mathbb{Z}[1/d]$. On the other side, every policy map has the form
$u \mapsto (u - s)/c$ with $c \in \{t, 1-t\}$ and $s \in \{0, t, 1-t\}$, so $(1-t)t^m \varphi^m(Lz) = z - Q(t)$ with
$Q$ an integer polynomial of degree at most $m+1$. A fixed point therefore solves
$z\bigl(1 - (1-t)t^m\bigr) = Q(t)$ (no fold) or $z\bigl(1 + (1-t)t^m\bigr) = Q(t) + (1-t)t^m$ (fold), and multiplying
by $d^{m+1}$ gives $z = N/D$ with $N$ an integer and $D = d^{m+1} \mp (d-a)a^m \equiv \pm a^{m+1} \pmod d$, which is coprime to $d$. A point of $(t, \tfrac12)$
in both $\mathbb{Z}[1/d]$ and $\tfrac1D\mathbb{Z}$ would be an integer, which is impossible. Finally, $\tfrac12$ is not a
boundary fixed point: if the continued map sends $\tfrac12$ to $\tfrac12$, the same limit argument shows that $L$ has
depth exactly $m$ at $\tfrac12$; by symmetry so does the other branch, and then $\tfrac12 \in J$.
\end{proof}

The strict half of the rule is a statement that every point eventually escapes from the gap set. The next proposition
turns escape into a bound.

\begin{proposition}[escape implies strict]\label{prop:escape}
Put $N_0 = J$, and let $N_{k+1}$ be the set of $z \in J$ such that $R_{I,L}(z) \in N_k$ for every full-depth branch $L$
of the component $I$ containing $z$. If $N_K = \emptyset$ for some $K$, then
\[
\sup W \le V^\ast < V_m, \qquad C_b(t) \le V^\ast/2 < V_m/2,
\]
where $V^\ast$ is the largest value $A_w/(1-\rho_w)$ among the words made of $j \le K$ blocks of one expensive and $m$
cheap letters followed by one block of one expensive and $m+1$ cheap letters. The same conclusion holds if $N_k$ is
computed with every component replaced by its closure and every return map by its continuous extension: those sets are
larger, are finite unions of closed intervals computable in exact arithmetic, and their emptiness implies
$N_K = \emptyset$.
\end{proposition}

\begin{proof}
A point of $[t, \tfrac12]$ outside $J$ has a branch $L$ with $Lz \in S_{m+1}$, hence a legal block of one expensive and
$m+1$ cheap letters. A point $z \in J \setminus N_{k+1}$ has a full-depth branch whose return lands in
$(t,\tfrac12] \setminus N_k$. Following these choices, every $z \in [t, \tfrac12]$ has a legal word of $j \le K$ blocks
with $m$ cheap letters and one closing block with $m+1$; after a fold the next block uses the mirrored letters, which
leaves $A_w$ and $\rho_w$ unchanged. The block maps $g_k(v) = 2 - t^k + (1-t)t^k v$ are increasing contractions, $g_m$
fixes $V_m$, and $g_{m+1}(V_m) < V_m$ because $V_{m+1} < V_m$. So each composite has its fixed point, the value of its
word, below $V_m$. Lemma~\ref{lem:contraction} with $V = V^\ast$, and the word A on $[0,t]$, give the bounds. For the
closed version, induction on $k$ shows that $N_k$ lies inside its closed counterpart, since a point of $J$ lies in
exactly one closed component.
\end{proof}

A fixed point $p$ of the kind in Conjecture~\ref{conj:d2} never escapes: its only full-depth branch returns it to
itself, so $p \in N_k$ for every $k$. A point can survive every escape test without being fixed, so the strict half is not a pointwise converse.
Theorem~\ref{thm:M} proves the strict half under a sufficient condition: every component has a full-depth return map
with no fixed point on the closure of that component.

\begin{theorem}[escape without a fixed point]\label{thm:M}
Let $t \in (0, \tfrac12)$. Suppose that on every component $I$ of $J$ some full-depth return map $R_{I,L}$ has no fixed
point on $\bar I$. Then the closed escape sets of Proposition~\ref{prop:escape} are empty from some $K$ on; hence
$\sup W < V_m$ and $C_b(t) < V_m/2$.
\end{theorem}

In words: one return map per component that moves every point is enough to empty the gap set, however many components
there are and however they map into one another. The reason is that such a return map always moves points to the left,
toward $t$, so the leftmost point that never escapes would have to move further left and still never escape. Two facts
make this work. Every full-depth branch sends one end of its component exactly onto an edge of the band, which the
fold carries to $t$. And a map without a fixed point on an interval moves every point the same way.

\begin{proof}
\emph{Edge step.} Let $I$ be a component with $\sup I < \tfrac12$, $L$ a full-depth branch and $L'$ the other branch,
of depth $n' \le m$; write $y(z) = \varphi^m(Lz)$ and $y'(z) = \varphi^{n'}(L'z)$, affine and increasing on $\bar I$
with slopes $1/\bigl((1-t)t^m\bigr)$ and $1/\bigl((1-t)t^{n'}\bigr)$. Both ends of $I$ lie in $(t, \tfrac12)$ and outside
$J$, since $z \le t + (1-t)t^{m+1}$ gives $Cz \in S_{m+1}$. Suppose $y$ maps both ends of $I$ into the open band. Then
the cheap orbit of $L$ at an end $e$ follows the affine continuation and avoids the edges (an orbit through $t$ or
$1-t$ stays in $\{0,1\}$ from the next step on), so $n_L(e) = m$ and $Le \notin S_{m+1}$. As $e \notin J$,
$L'e \in S_{m+1}$, and the same continuation puts $y'(e)$ in the closed band but not in the open one: $y'(e)$ is $t$
or $1-t$. Hence $y'$ maps $\bar I$ onto $[t, 1-t]$, and $|I| = (1-2t)(1-t)t^{n'}$. Then $y(\bar I)$ has length
$(1-2t)t^{n'-m} \ge 1 - 2t$ and lies inside the open band of length $1 - 2t$, which is impossible. So $y$ maps an end
$e$ of $I$ to $t$ or $1-t$, and $R_{I,L}(e) = t < e$.

\emph{Direction.} On each component choose $L$ as in the hypothesis. The difference $R_{I,L} - \mathrm{id}$ is
continuous on $\bar I$ and never $0$, so it has one sign. If $\sup I < \tfrac12$, the edge step makes it negative. If
$\sup I = \tfrac12$, then $R_{I,L}(\tfrac12) \le \tfrac12$ because of the fold and differs from $\tfrac12$, so again it
is negative: $R_{I,L}(z) < z$ on $\bar I$.

\emph{Minimum.} The closed sets $\bar N_0 = \bar J$ and
\[
\bar N_{k+1} = \bigcup_I \bigl\{ z \in \bar I : R_{I,L}(z) \in \bar N_k \text{ for every full-depth } L \text{ of } I \bigr\}
\]
are nested and compact. If none is empty, their intersection $\Lambda$ is nonempty and compact; let $w = \min \Lambda$.
For each $k$, $w$ lies in $\bar N_{k+1}$ through some component, and there are finitely many, so one component $I$
serves infinitely many $k$. By nesting, $R_{I,L}(w) \in \bar N_k$ for every $k$, so $R_{I,L}(w) \in \Lambda$ for the chosen
$L$, while $R_{I,L}(w) < w$. This contradicts the choice of $w$. Proposition~\ref{prop:escape} finishes the proof.
\end{proof}

\paragraph{What is proved and what is open.} At a rational weight, Lemma~\ref{lem:boundary} and Theorem~\ref{thm:M}
give the strict half of Conjecture~\ref{conj:d2} except in one configuration: a symmetric component on which both
return maps have a fixed point. In exact computations at the $3635$ weights in $(\tfrac15, \tfrac12)$
with denominator from $20$ to $200$, symmetric components occur only as the single component containing $\tfrac12$. At
the $960$ weights in $(\tfrac1{10}, \tfrac12)$ with denominator at most $110$ where this happens, the escape sets of
Proposition~\ref{prop:escape} empty, so the cheap-run bound is strict there. The tight half, $\sup W \ge V_m$ at a
fixed point of the rule, is proved only weight by weight, by exact lower-bound certificates of the kind behind
Table~\ref{tab:family}. Such a bound must hold for every play from the fixed point, including plays through the dips,
where $W$ falls to $1$. At all $1115$ weights in $(\tfrac15, \tfrac12)$ with denominator at most $110$, the rule and
the exact escape computation agree: at the $636$ weights without a fixed point of the rule the escape sets empty. At
the $479$ weights with one they cannot empty, because the fixed point belongs to every escape set. As a check on the program, its escape sets stay nonempty for as long as it runs: $12$ steps at $339$ of these weights, and fewer at the other $140$, where it stops once its list of intervals passes $4000$. At irrational $t$ the open and closed readings of the gap set could differ, and nothing is proved there
beyond Theorem~\ref{thm:M}.

\section{Zero defect forces an affine map at every weight}\label{app:zero}

The exact equation at one weight $t$ says that $f$ sits on its chord at one interior point of each
pair. The proof has three steps. A Bernstein--Doetsch-type theorem upgrades this, for a function
bounded from above, to the same statement at every interior point of every pair, but only on an
open interval. A function that sits on every one of its chords is a line. The endpoint values are
then forced onto that line by the equation itself, used once with an endpoint as one argument.

\begin{proposition}\label{prop:zero}
Let $t \in (0,1)$ and let $f$ be a bounded real function on $[0,1]$ with $\Def_t(f) = 0$. Then $f$
is affine on $[0,1]$.
\end{proposition}

\begin{proof}
\emph{Step 1: every weight on the open interval.} Let $I = (0,1)$. For $x, y \in I$ the point
$tx + (1-t)y$ lies in $I$, and $\Def_t(f) = 0$ gives
\begin{equation}\label{eq:exact-t}
f\bigl(tx + (1-t)y\bigr) = t f(x) + (1-t) f(y) \qquad (x, y \in I).
\end{equation}
In words, the restriction of $f$ to $I$ satisfies the exact equation at the weight $t$. This is
inequality (9) of Páles \cite{pales2000} (Corollary~1, p.~201) with $n = 1$, constant coefficients
$\lambda_0 = t$ and $\lambda_1 = 1 - t$, both positive, so that his assumption (A1) holds; the means
$M_0(x,y) = x$ and $M_1(x,y) = y$, as (A2) requires; and $M(x,y) = tx + (1-t)y$, continuous in each
variable, as (A3) requires. Since $f$ is bounded, it is locally bounded from above on $I$. Corollary~1
then says that $f$ is convex on $I$. The function $-f$ is also bounded and also satisfies
\eqref{eq:exact-t}, so $-f$ is convex on $I$ as well. (The same follows from his Corollary~2, p.~202,
with $\delta = 0$.) Hence
\begin{equation}\label{eq:exact-all}
f\bigl(\lambda x + (1-\lambda)y\bigr) = \lambda f(x) + (1-\lambda) f(y) \qquad (x, y \in I,\ \lambda \in [0,1]).
\end{equation}
In words, on the open interval $f$ satisfies the exact equation at every weight.

\emph{Step 2: a line on the open interval.} Equation \eqref{eq:exact-all} is condition (iii) of
Theorem~1 of Nikodem and Wąsowicz \cite{nikodemwasowicz1995} (p.~160) on the interval $I$, with
their $g$ equal to $f$. Their condition (i) then gives an affine $h$ with $f \le h \le f$ on $I$,
so $f(u) = \alpha + \beta u$ for $u \in I$. Their Corollary (p.~163) is the form of this theorem for
a positive constant $\varepsilon$; at $\varepsilon = 0$ we use the theorem itself. An elementary
route gives the same: for $0 < a < b < 1$, \eqref{eq:exact-all} with $x = a$, $y = b$ says that $f$
coincides with its chord on $[a,b]$, and the chords of nested intervals agree.

\emph{Step 3: the endpoints.} Take $x = 0$ and $y = u \in I$ in the definition of $\Def_t(f) = 0$.
The point $(1-t)u$ lies in $I$, so
$\alpha + \beta(1-t)u = t f(0) + (1-t)(\alpha + \beta u)$, which reduces to $t f(0) = t\alpha$.
Since $t > 0$, $f(0) = \alpha$. Take $x = u \in I$ and $y = 1$. The point $tu + 1 - t$ lies in $I$,
so $\alpha + \beta(tu + 1 - t) = t(\alpha + \beta u) + (1-t) f(1)$, which reduces to
$(1-t)(\alpha + \beta) = (1-t) f(1)$. Since $t < 1$, $f(1) = \alpha + \beta$. So
$f(u) = \alpha + \beta u$ on all of $[0,1]$.
\end{proof}

Each hypothesis is used. Boundedness enters only in Step~1, where local boundedness on $(0,1)$ is
sufficient (Step~1 applies Corollary~1 to $f$ and to $-f$, so it needs bounds above and below); some regularity of this kind is necessary, by the additive functions of
Section~\ref{sec:quotient}. Both $t > 0$ and $t < 1$ are used in Step~3, and the
statement fails at the excluded weights, since $\Def_0(f) = 0$ for every $f$. Step~3 is needed
because Páles works on open intervals: the indicator $k$ of $(0,1)$ is affine on $(0,1)$ but not on
$[0,1]$, and its defect is $1$ at every weight, attained at $(x,y) = (1,0)$, so it is excluded by
the endpoint equations and by nothing earlier.

The same open-interval point arises for the upper bound recalled in Section~1. Páles's Corollary~2
bounds an all-weights defect on an open interval only, and the indicator $k$ shows that the restriction
to $(0,1)$ can miss the whole defect: there its defect is $0$, while $\E(k) = \tfrac12$. The comparison
in his proof of Theorem~1 needs nothing open, and gives the bound on $[0,1]$ directly.

\begin{lemma}\label{lem:closed}
Let $t \in (0,1)$ and let $f$ be a bounded real function on $[0,1]$. Then
\[
\bigl| f\bigl(\lambda x + (1-\lambda)y\bigr) - \lambda f(x) - (1-\lambda) f(y) \bigr|
\le \frac{\Def_t(f)}{\min(t,1-t)} \qquad (x, y \in [0,1],\ \lambda \in [0,1]).
\]
\end{lemma}

In words, a function that misses the equation by at most $\Def_t(f)$ at the one weight $t$ misses it by
at most $\Def_t(f)/\min(t,1-t)$ at every weight, endpoints included.

\begin{proof}
Write $\delta = \Def_t(f)$. The case $x = y$ is immediate, and replacing $(x, y, \lambda)$ by $(y, x, 1-\lambda)$
turns $x > y$ into $x < y$, so fix $x < y$ in $[0,1]$. Subtract from $f$ its chord through $x$ and $y$:
$g(u) = f(u) - \ell(u)$, with $\ell$ affine and $\ell(x) = f(x)$, $\ell(y) = f(y)$. Then $g(x) = g(y) = 0$,
and $g$ has the same fixed-weight defect as $f$, since the defect of an affine map is $0$. Let
$K = \sup_{[x,y]} g$, finite because $f$ is bounded, and $K \ge 0$. Put $m = tx + (1-t)y$. A point
$z \in [x,m]$ is $z = tx + (1-t)w$ with $w = (z - tx)/(1-t) \in [x,y]$, so
$g(z) \le t g(x) + (1-t) g(w) + \delta \le (1-t)K + \delta$. A point $z \in [m,y]$ is
$z = tw + (1-t)y$ with $w = (z - (1-t)y)/t \in [x,y]$, so $g(z) \le tK + \delta$. Taking the supremum over
$z \in [x,y]$ gives $K \le \max(t,1-t)K + \delta$, that is, $K \le \delta/\min(t,1-t)$. This bounds
$f(\lambda x + (1-\lambda)y) - \lambda f(x) - (1-\lambda) f(y)$ from above; the same argument applied to $-f$,
which has the same defect, bounds it from below.
\end{proof}

The proof uses only pairs of points of $[x,y] \subseteq [0,1]$, endpoint pairs included, which are
the pairs the open-interval statement leaves out. The Corollary of Nikodem and Wąsowicz
\cite{nikodemwasowicz1995} (p.~163) is stated on any interval, so on $[0,1]$ it gives, for
$\Def_t(f) > 0$, an affine map within half the bound of the lemma. Hence
$\E(f) \le \Def_t(f)/(2\min(t,1-t))$, so $C_b(t) \le 1/(2\min(t,1-t))$, which is $2$ at $t = \tfrac14$, above
the exact value of Theorem~\ref{thm:main}. The indicator $k$ meets the lemma with room to spare: its
all-weights defect and its defect at $t$ are both $1$, and $\E(k) = \tfrac12$. The lemma at
$\Def_t(f) = 0$, with $x = 0$ and $y = 1$, gives $f(u) = (1-u) f(0) + u f(1)$ for every $u \in [0,1]$, so the lemma
alone proves Proposition~\ref{prop:zero} a second time, with no separate endpoint step and no appeal to Páles or to Nikodem and Wąsowicz.

\section{\texorpdfstring{A continuous extremal function at $t = \tfrac25$}{A continuous extremal function at t = 2/5}}\label{app:ramp}

Throughout, $t = \tfrac25$, $q = \tfrac35$, $V = 508539460/244126801$ and $z_0 = 122033350/244126801$, as in
Section~\ref{sec:twofifths}; the policies A--D and their multipliers $c_P \in \{t, q\}$ are those of its table.

\paragraph{The idea.} The bounded witness $W'$ of Section~\ref{sec:twofifths} drops discontinuously to $1$ at the dips
$\tfrac25$ and $\tfrac35$. A continuous function cannot drop, so we let it fall along a straight ramp of slope $s$ instead.
Two things could go wrong. The ramps could create a new pair $(x, y)$ with defect above $1$, and they could pull down the
values on the periodic orbit that carries the peak $V$. Neither happens. The ramps break nothing at any slope. Once the
slope is at least $183$, a ramp stop can still lower a point that the orbit's trees visit, but it costs too much to pull
down any value on the orbit.

\paragraph{Strategy.} The witness is again a Bellman function, now with one more way for a play to stop: anywhere, at a
price proportional to its distance from an endpoint. The proof rests on three facts. (i) Every policy map has slope $1/c_P$ and
multiplier $c_P$, so the recursion copies slopes without amplifying them, and the new function is $s$-Lipschitz
(Lemma~\ref{lem:ramplip}). (ii) A Lipschitz function inherits each policy inequality from an endpoint to a neighbourhood of
that endpoint, which replaces the jump of $W'$ in the case analysis. (iii) Away from those neighbourhoods the new function
looks like $W'$: values at least $\tfrac75$, except in V-shaped wells of slope $s$ at the dips, and two wells combine exactly
where two dips did (Lemma~\ref{lem:rampbounds}, Theorem~\ref{thm:rampadm}). The height is a finite exact computation
(Proposition~\ref{prop:rampheight}).

\paragraph{Definitions.} Fix slopes $s > 0$ and $0 \le b \le s$. Write $d_{01}(z)$ for the distance from $z$ to $\{0,1\}$,
$d_{\mathrm{dip}}(z)$ for the distance to $\{\tfrac25, \tfrac35\}$, and $d_{\mathrm{cap}}(z)$ for the distance to
$\{\tfrac{12}{25}, \tfrac{13}{25}\}$. For a bounded function $F$ on $[0,1]$ put
\begin{equation}\label{eq:T}
(TF)(z) = \min\Bigl( s\,d_{01}(z),\ \ 2 + b\,d_{\mathrm{cap}}(z),\ \min_{P \text{ legal at } z} \bigl[ 1 + c_P\, F\bigl(\varphi_P(z)\bigr) \bigr] \Bigr),
\qquad z \in [0,1].
\end{equation}
In words, $TF(z)$ is the cheapest of three moves: stop at once, paying $s$ times the distance to an endpoint; stop at a cap
point, paying $2$ plus $b$ times the distance to it; or take one legal policy step and pay $1$ plus the multiplier times
$F$ at the new point. With $b = s$ the fixed point below is the function $H_s$ of \eqref{eq:ramp}.

\begin{lemma}[fixed point]\label{lem:ramplip}
$T$ has exactly one bounded fixed point $H = H_{s,b}$. It is nonnegative, $s$-Lipschitz (so continuous), symmetric,
$H(1-z) = H(z)$, and $H(0) = H(1) = 0$.
\end{lemma}

\begin{proof}
For bounded $F$ and $G$, each policy term of $TF$ and $TG$ differs by at most $c_P\|F - G\|_\infty \le q\|F-G\|_\infty$, and
a minimum of terms moves by at most the largest move, so $T$ is a contraction of modulus $q$ on the bounded functions and
has exactly one bounded fixed point. Let $K$ be the set of nonnegative $s$-Lipschitz functions on $[0,1]$ that vanish at
$0$ and $1$; it is nonempty and closed under uniform limits, so it suffices to show $T(K) \subseteq K$. Take $F \in K$.
The A-term $z \mapsto 1 + tF(\tfrac52 z)$ on $[0, \tfrac25]$ has slope at most $t \cdot \tfrac52 \cdot s = s$, and likewise
the B-, C- and D-terms, since each map has slope $1/c_P$. At $z = \tfrac25$ the A-term is $1 + tF(1) = 1$ and the C-term is
$1 + qF(0) = 1$, so ``A on $[0, \tfrac25]$, C on $[\tfrac25, 1]$'' is one continuous, piecewise $s$-Lipschitz function
$g_1$, hence $s$-Lipschitz. In the same way ``B on $[0, \tfrac35]$, D on $[\tfrac35, 1]$'' is an $s$-Lipschitz function
$g_2$, both pieces being $1$ at $\tfrac35$. The legal policies are A and B on $[0, \tfrac25)$, B and C on
$(\tfrac25, \tfrac35)$, and C and D on $(\tfrac35, 1]$, and the extra legal policy at $\tfrac25$ or $\tfrac35$ gives the
spliced value, so
\[
TF = \min\bigl( s\,d_{01},\ 2 + b\,d_{\mathrm{cap}},\ g_1,\ g_2 \bigr).
\]
In words, $TF$ is the lower envelope of four functions, each $s$-Lipschitz because $b \le s$, so $TF$ is $s$-Lipschitz. It
is nonnegative, and it vanishes at $0$ and $1$ because $s\,d_{01}$ does and the other three terms are at least $1$. So
$T(K) \subseteq K$, and the fixed point, the limit of $T^n F$, lies in $K$. Reflection $z \mapsto 1-z$ exchanges A with D,
B with C and the two cap points and fixes $d_{01}$, so it commutes with $T$, and the unique fixed point is symmetric.
\end{proof}

The condition $b \le s$ is sufficient here. It is not idle: for $s = 70$ and $b = 2s = 140$, the pair
$x = \tfrac{60009}{100000}$, $y = \tfrac{40009}{100000}$ has defect exactly $\tfrac{10063}{10000}$.

\begin{lemma}[bounds]\label{lem:rampbounds}
For every $z \in [0,1]$:
\begin{enumerate}
\item[(a)] $H(z) \le 1 + c_P\, H(\varphi_P(z))$ for every policy P legal at $z$, and $H(z) \le V$;
\item[(b)] $H(z) \le s\,d_{01}(z)$, $H(\tfrac{12}{25}) \le 2$, $H(\tfrac{13}{25}) \le 2$, and $H(\tfrac25) = H(\tfrac35) \le 1$;
\item[(c)] $H(z) \ge \min\bigl(s\,d_{01}(z), 1\bigr)$;
\item[(d)] $H(z) \ge \min\bigl(s\,d_{01}(z),\ \tfrac75,\ 1 + s\,d_{\mathrm{dip}}(z)\bigr)$.
\end{enumerate}
\end{lemma}

In words, $H$ obeys every policy inequality and never exceeds $V$, and it can be small only on an endpoint ramp, where it
equals $s\,d_{01}$ once it is below $1$, or in a V-shaped well of slope $s$ around a dip.

\begin{proof}
(a) The policy inequalities are the third term of \eqref{eq:T} at the fixed point. For $H \le V$: the upper half of the
proof of Lemma~\ref{lem:contraction} uses only that the function is bounded, satisfies the policy inequalities and is
symmetric, so Table~\ref{tab:cover25} gives $\sup H \le V$, exactly as in (F2).
(b) The first two terms of \eqref{eq:T}, and policy A at $\tfrac25$ (B at $\tfrac35$), which lands on $1$, where $H = 0$;
the equality is the symmetry.
(c) Each term of \eqref{eq:T} is $s\,d_{01}(z)$, at least $2$, or at least $1$ because $H \ge 0$.
(d) By (c), a policy term is at least $1 + c_P \min\bigl(s\,d_{01}(\varphi_P z), 1\bigr)$. The map $\varphi_P$ has slope
$1/c_P$, so $c_P\, d_{01}(\varphi_P z)$ is the distance from $z$ to the nearer of the two points that $\varphi_P$ sends to
$0$ and $1$, and those points lie in $\{0, \tfrac25, \tfrac35, 1\}$. So a policy term is at least
$\min\bigl(1 + s\,d_{01}(z),\ 1 + s\,d_{\mathrm{dip}}(z),\ 1 + t\bigr)$, and $1 + s\,d_{01}(z) \ge s\,d_{01}(z)$,
$1 + t = \tfrac75$. The cap term is at least $2$.
\end{proof}

\begin{theorem}[admissibility]\label{thm:rampadm}
$\Def_{2/5}(H_{s,b}) \le 1$ for every $s > 0$ and every $0 \le b \le s$.
\end{theorem}

No smallness of $1/s$ enters: the bound holds at every slope.

\begin{proof}
Write $H = H_{s,b}$, $z = tx + qy$ and $\Delta = H(z) - tH(x) - qH(y)$. Each case below is sufficient for its side of
the bound, and the cases on each side exhaust $[0,1]^2$.

\emph{Upper side, $\Delta \le 1$.} Since $H \le s\,d_{01}$ everywhere, either equality holds at $x$ or at $y$ (case U1), or
it is strict at both (case U2).

U1: $H(x) = s\,d_{01}(x)$. Let $e$ be the endpoint nearest $x$ and $z' = te + qy$, so that $|z - z'| = t\,d_{01}(x)$. By
Lemma~\ref{lem:ramplip}, $H(z) \le H(z') + s t\, d_{01}(x) = H(z') + tH(x)$. If $e = 0$ then $z' = qy \le q$ and policy B
takes $z'$ to $y$. If $e = 1$ then $z' \ge t$ and policy C takes $z'$ to $y$. Either way
$H(z') \le 1 + qH(y)$ by Lemma~\ref{lem:rampbounds}(a), so $H(z) \le 1 + tH(x) + qH(y)$. The case $H(y) = s\,d_{01}(y)$ is
the same with policies A and D.

U2: $H(x) < s\,d_{01}(x)$ and $H(y) < s\,d_{01}(y)$. Then $H(x), H(y) \ge 1$ by Lemma~\ref{lem:rampbounds}(c). If
$H(x) \ge \tfrac75$, the right side $1 + tH(x) + qH(y)$ is at least $2 + t^2 = 2.16$, and if $H(y) \ge \tfrac75$ it is at
least $2 + tq = 2.24$. Both exceed $V \approx 2.0831$, which bounds $H(z)$. Otherwise Lemma~\ref{lem:rampbounds}(d) gives
$H(x) \ge 1 + s|x - \delta_x|$ and $H(y) \ge 1 + s|y - \delta_y|$, with $\delta_x$, $\delta_y$ the dips nearest $x$ and
$y$. The point $z^\ast = t\delta_x + q\delta_y$ is one of $\tfrac25$, $\tfrac{12}{25}$, $\tfrac{13}{25}$, $\tfrac35$, where
$H(z^\ast) \le 2$ by Lemma~\ref{lem:rampbounds}(b), and $|z - z^\ast| \le t|x - \delta_x| + q|y - \delta_y|$. So
\[
H(z) \le 2 + s\bigl(t|x - \delta_x| + q|y - \delta_y|\bigr) \le 2 + t\bigl(H(x) - 1\bigr) + q\bigl(H(y) - 1\bigr) = 1 + tH(x) + qH(y).
\]
In words, a pair of wells costs at most what the matching pair of dips cost, plus the climb, and the climb is paid for by
the wells' own height.

\emph{Lower side, $\Delta \ge -1$, that is, $tH(x) + qH(y) \le 1 + H(z)$.} The left side is at most $V$, so only
$H(z) < V - 1 \approx 1.0831$ needs work. Then $H(z) < \tfrac75$, and Lemma~\ref{lem:rampbounds}(d) leaves two cases.

L1: $H(z) \ge s\,d_{01}(z)$, hence $H(z) = s\,d_{01}(z)$ by (b). Since $d_{01}(x) = \min(x, 1-x)$ and likewise for $y$, and $\min(z, 1-z)$ is concave,
$tH(x) + qH(y) \le s\bigl(t\,d_{01}(x) + q\,d_{01}(y)\bigr) \le s\min(z, 1-z) = H(z)$.

L2: $H(z) \ge 1 + s|z - \delta|$, with $\delta$ the dip nearest $z$; put $e = z - \delta$. Move $(x, y)$ along the segment
toward $(0,0)$ if $e > 0$, or toward $(1,1)$ if $e < 0$, to the point $(x', y')$ with $tx' + qy' = \delta$. It exists by
the intermediate value theorem, and both coordinates move the same way, so $t|x - x'| + q|y - y'| = |e|$. By
Lemma~\ref{lem:ramplip}, $tH(x) + qH(y) \le tH(x') + qH(y') + s|e|$. It remains to show the splitting bound
\begin{equation}\label{eq:rampsplit}
tH(x') + qH(y') \le 2 \qquad \text{whenever } tx' + qy' \in \{\tfrac25, \tfrac35\},
\end{equation}
the analogue of (F6) for $H$. Take $tx' + qy' = \tfrac25$. Then $x' \le \tfrac25$ or $y' \le \tfrac25$. If $x' \le \tfrac25$,
policy A gives $H(x') \le 1 + tV$ and $H(y') \le V$, so the left side is at most $t + (t^2 + q)V = 0.4 + 0.76\,V \approx 1.9832$.
If $y' \le \tfrac25$, the same bound on $H(y')$ gives at most $q + (t + tq)V = 0.6 + 0.64\,V \approx 1.9332$. Both are at most
$2$. The first needs exactly $V \le \tfrac{40}{19} \approx 2.105$, which holds. The case $\tfrac35$ is the mirror image, with
policy D. So $tH(x) + qH(y) \le 2 + s|e| \le 1 + H(z)$.
\end{proof}

\begin{proposition}[height]\label{prop:rampheight}
For every real $s > 0$, $H_{s,s}(z_0) = V$ if and only if $s \ge s_* = \tfrac{70398462240}{384904741} \approx 182.898$.
Also $H_{s,s}(z_0) < V - 9 \times 10^{-5}$ for every $s \le 182$.
\end{proposition}

In words, $s_*$ is the least slope that keeps the peak within this family, so slope $183$ is enough and slope $182$ is not.

\begin{proof}
Let $z_0, \dots, z_{11}$ be the orbit of $z_0$ under the word CACAAABDADAA, with values $v_0 = V$ and
$v_i = 1 + c_i v_{i+1}$ (indices mod $12$), as in (F7). For each $i$, the tree of (F7) rooted at $z_i$ is extended so that
every node $u$, reached with cost so far $a$ and multiplier $r$, also offers the two stops of \eqref{eq:T}, at costs
$a + r s\,d_{01}(u)$ and $a + r(2 + s\,d_{\mathrm{cap}}(u))$. A leaf at an endpoint scores $a$, an interior leaf $u$ scores
$a + r\min(s\,d_{01}(u), 1)$, which is a lower bound by Lemma~\ref{lem:rampbounds}(c), and a leaf at an orbit point $z_j$
scores $a + r v_j$. The exact script checks that every stop and every leaf scores at least $v_i$.

These checks suffice. Put $\varepsilon = \max_i \bigl(v_i - H(z_i)\bigr)$ and suppose $\varepsilon > 0$. Unrolling
$H = TH$ down a tree shows that $a + rH(u) \ge v_i - q\varepsilon$ at every node: at a leaf because $H(z_j) \ge v_j -
\varepsilon$ and an orbit leaf has $r \le q$ (the root always branches, so an orbit leaf lies at depth at least $1$, and each step multiplies $r$ by $t$ or $q$), and at an inner node because $a + rH(u)$ is the minimum of its stops and its
children. At the root, $H(z_i) \ge v_i - q\varepsilon$ for every $i$, so $\varepsilon \le q\varepsilon$, a contradiction.
Hence $H(z_0) \ge V$, and $H \le V$ by Lemma~\ref{lem:rampbounds}(a).

At $s = s_*$ the trees close in exact rational arithmetic, with $72$ branching nodes. The only stop with zero slack is the
ramp stop at the end of the play BDCADC from $z_0$; at $s = 183$ the smallest slack is $1.0 \times 10^{-5}$.
These branching nodes keep a distance of more than $0.00729$ from $\{0, 1\}$ and at least $0.0093$ from the cap points, so for large $s$
the new stops never bind, and the tree has the same 72 branching nodes as (F7). Every score increases with $s$, and so does $H_{s,s}$:
the right side of \eqref{eq:T} increases with $s$ and $b$, so the iterates from $0$, and their limits, are ordered. This gives
$H_{s,s}(z_0) = V$ for every real $s \ge s_*$. For the rest, $H$ is at most the cost of any play, because each policy step
and each stop is one term of the minimum in \eqref{eq:T}. From $z_0$ the play BDCADC is legal and ends at a point at distance
$0.0072993$ from $0$ with multiplier $0.013824$; stopping there costs exactly $V$ at $s = s_*$, less for every smaller $s$, and $V - 9.065 \times 10^{-5}$
at $s = 182$.
\end{proof}

\begin{sloppypar}\noindent
Two scripts check the trees, written independently from the same definitions:
\texttt{p34\_routeQ\_ramp\_tree\_t2-5.py}, which finds the least integer slope $183$ by bisection, and
\texttt{p34\_routeQ\_ramp\_tree\_t2-5\_indep.py}, which also reports the play at $s = 182$. A third script, \texttt{p34\_routeQ\_ramp\_threshold\_t2-5.py}, runs both at $s = s_*$, where they close, and at $s_* - 10^{-9}$, where both fail at that stop. In each, three controls must
fail and do: the target at $z_0$ raised to $V + 10^{-9}$, a fictitious cap point of value $1$ at $z_3$, and the slope $182$.
\end{sloppypar}

The two parts combine as in Section~\ref{sec:twofifths}: $H_{183,183}$ is continuous, vanishes at the endpoints, has defect
at most $1$ and height $V$, so it attains $C_{\mathrm{cont}}(\tfrac25) = C_b(\tfrac25) = V/2$. The argument uses the upper
cover of Table~\ref{tab:cover25} and the trees of (F7), but not $W'$ itself. Its weight-specific inequalities are
$V < 2 + t^2$ in case U2 and $V \le \tfrac{40}{19}$ in \eqref{eq:rampsplit}. The first fails at $t = \tfrac15$, so nothing
here settles that weight.

\section{Proof of Proposition~\ref{prop:interval}}\label{app:interval}

Let $1 - 1/\sqrt2 \le t \le \tfrac12$ and $q = 1 - t$. The weights above $\tfrac12$ follow from $C_b(t) = C_b(1-t)$ and
the same identity for $C_{\mathrm{cont}}$. Write $V_1 = (2-t)/(1-t+t^2)$, the value $V_m$ of Section~\ref{sec:near} at
$m = 1$. Let $F$ be the extremal one-sided function of \cite{dhr2006} for the weight pair $(t, q)$: the largest bounded
$h$ with $h(0), h(1) \le 0$ and $h(tx + qy) \le 1 + t\,h(x) + q\,h(y)$ for all $x, y$. It exists and is lower
semicontinuous \cite[Theorem~2.4 and Proposition~2.6]{dhr2006}. It is symmetric, because the reflection
$h \mapsto h(1 - \cdot)$ maps the class onto itself.

\emph{A floor.} The function $g$ equal to $0$ at the endpoints, $1$ at $t$ and $q$, and $1 + t$ elsewhere belongs to
the class: two endpoint inputs give the outputs $0$, $t$, $q$ or $1$, each within its bound. An endpoint and an
interior input give a right side of at least $1 + t$, and two interior inputs give at least $2$. So $F \ge g \ge 0$, and
$F$ vanishes at $0$ and $1$. The pair $(1, 0)$ gives $F(t) \le 1$, so $F(t) = F(q) = 1$, and $F \ge 1 + t$ at every
other interior point.

\emph{A ceiling.} $F$ satisfies the policy inequalities, and the proofs of Lemma~\ref{lem:contraction} and
Lemma~\ref{lem:cheaprun} use nothing else, so $\sup F \le V_{m_g(t)} \le V_1$ once $m_g(t) \ge 1$. That holds here.
For $z \in [t, \tfrac12]$, $Cz = (z - t)/q \le (\tfrac12 - t)/q \le t$, because $(1-t)^2 \le \tfrac12$, so $Cz \in S_1$.
For $z \in [\tfrac12, q]$, $Bz = z/q \ge q$ for the same reason. At $t = \tfrac12$ the one-letter word A alone gives
$\sup F \le 2 = V_1$.

\emph{The lower inequality.} Write $z = tx + qy$. It remains to show $F(z) \ge t F(x) + q F(y) - 1$. If $x = y$ or both
are endpoints, this is immediate. If exactly one input is an endpoint, $z$ is interior, so $F(z) \ge 1$, and the right
side is at most $q V_1 - 1 \le 1$, since $2(1 - t + t^2) - (1-t)(2-t) = t + t^2 \ge 0$. If both inputs are interior and
$z$ is not $t$ or $q$, then $F(z) \ge 1 + t$ and the right side is at most $V_1 - 1 \le 1 + t$, since
$V_1 - 2 = t(1-2t)/(1-t+t^2) \le t$. If $z = t$, one input is at most $t$, and policy A bounds $F$ there by
$1 + t V_1$. When that input is $x$, $tF(x) + qF(y) \le t(1 + tV_1) + qV_1 = 2$ exactly. When it is $y$,
$tF(x) + qF(y) \le tV_1 + q(1 + tV_1) \le 2$, because $(1+t)(1-t+t^2) - t(2-t)^2 = (1-2t)^2$. The case $z = q$ is the
reflection. So $\Def_t(F) \le 1$.

\emph{Conclusion.} $F$ is admissible, so $C_b(t) \ge \sup F/2$ by Proposition~\ref{prop:quotient}. Every admissible
$h$ and its negative belong to the one-sided class, so $|h| \le F$ and $C_b(t) = \sup F/2$. The smoothings
$\inf_u [F(u) + L|z - u|]$ are $L$-Lipschitz, vanish at $0$ and $1$, keep both sides of the defect bound (the Remark
in Section~\ref{sec:twofifths}), and rise to $F$ at every point as $L \to \infty$, because $F$ is lower
semicontinuous. Their suprema therefore tend to $\sup F$. Once a smoothing is positive at $z$ it is not affine, since it
vanishes at $0$ and $1$, so its defect is positive by Proposition~\ref{prop:zero}, and the triple $(0, z, 1)$ in Lemma~\ref{lem:three} gives
$C_{\mathrm{cont}}(t) \ge \sup F/2$. \qed

\section{Proof of Theorem~\ref{thm:strict}}\label{app:strict}

Fix $t \in (0, \tfrac12)$, put $q = 1 - t$, $m = m_g(t)$ and $V = \min\{2 + t^2, V_1, 2 + (1-2t)t^m\}$. Each term
exceeds $2$, since $V_1 - 2 = t(1-2t)/(1-t+t^2) > 0$. Let $G$ be the capped Bellman function $W'$ of
Section~\ref{sec:family} with one more optional stop, of cost $V$, allowed at every point, so $G \le V$.

\emph{$G$ is admissible.} $G$ is bounded, vanishes at the endpoints and satisfies every policy inequality. On $(0,1)$,
$G \ge 1$, because every stop costs at least $2$ and every play pays $1$ at its first step. Policy A at $t$ lands on
the endpoint $1$, so $G(t) = 1$, and likewise $G(q) = 1$. At any other interior point no policy lands on an endpoint,
so $G \ge 1 + t$ there, and $G \le 2$ at the two cap points. For the upper side of the defect with two interior inputs:
if one input is not $t$ or $q$, then $1 + tG(x) + qG(y) \ge 2 + t^2 \ge V \ge G(z)$, since $2 + qt - (2 + t^2) =
t(1-2t) \ge 0$. If both are, $z$ is $t$, $q$ or a cap point, where $G \le 2$. Pairs with an endpoint are the policy
inequalities. The lower side is the case analysis of Appendix~\ref{app:interval} with $V$ in place of $V_1$: it needs
$qV \le 2$, $V \le 2 + t$ and $V \le V_1$, and all three hold.

\emph{$G$ reaches $V$.} The gap set $J$ of Definition~\ref{def:gap} is nonempty and open relative to $(t, \tfrac12]$,
so it contains an interval. Pick $z \in J$ outside the countable set $K = \mathbb{Q}(t) \cap [0,1]$. Each policy map
and its inverse has coefficients in $\mathbb{Q}(t)$, so every point of a play from $z$ lies outside $K$. No such play
reaches an endpoint or a cap point, and its only possible stops cost $V$. From a point outside $K$ every continuation
costs at least $1/q$: a stop costs $V \ge 2 \ge 1/q$, a step adds $1 + c/q \ge 1 + t/q = 1/q$, and an infinite play
costs at least $\sum_{i \ge 0} t^i = 1/q$. A play from $z$ either stops at once, at cost $V$, or starts with B or C. By
the definition of $J$, at most $m$ cheap steps then follow before a second expensive step or a stop. The first
expensive step and $k \le m$ cheap steps cost $2 - t^k$ and leave the multiplier $qt^k$, and what follows costs at
least $2$: a stop costs $V \ge 2$, and an expensive step followed by any continuation costs at least $1 + q/q = 2$. So
every play costs at least $2 - t^k + 2qt^k = 2 + (1-2t)t^k \ge 2 + (1-2t)t^m \ge V$, and $G(z) = V$.

\emph{Conclusion.} Proposition~\ref{prop:quotient} gives $C_b(t) \ge V/2$. $G$ is lower semicontinuous, by the
argument given for $W'$ in the proof of Proposition~\ref{prop:template}: the extra stop is a constant. So its
smoothings $\inf_u[G(u) + L|z - u|]$ are $L$-Lipschitz admissible functions that rise to $G(z) = V$. Once a smoothing is
positive at $z$ it is not affine, since it vanishes at $0$ and $1$, so its defect is positive by Proposition~\ref{prop:zero}, and the triple
$(0, z, 1)$ in Lemma~\ref{lem:three} gives $C_{\mathrm{cont}}(t) \ge V/2 > 1$. \qed

\section{Increasing scales reach the continuous constant}\label{app:increasing}

\begin{proposition}\label{prop:increasing}
Let $t \in (0,1)$. The supremum of $\E(g)/\Def_t(g)$ over strictly increasing, continuous, piecewise-linear $g$ on
$[0,1]$ with $g(0) = 0$, $g(1) = 1$ and $\Def_t(g) > 0$ equals $C_{\mathrm{cont}}(t)$. So does the supremum over all
strictly increasing continuous $g$ with these endpoint values.
\end{proposition}

\begin{proof}
Every such $g$ is continuous, so both suprema are at most $C_{\mathrm{cont}}(t)$, and the piecewise-linear one is the
smaller. It remains to reach $C_{\mathrm{cont}}(t)$ with piecewise-linear $g$. Take a continuous $f$ with
$\Def_t(f) > 0$. Adding an affine map changes neither $\Def_t$, since affine maps satisfy the equation exactly, nor
$\E$, since the infimum in $\E$ already runs over all affine maps. So $h(x) = f(x) - (1-x)f(0) - xf(1)$ has the ratio of $f$ and vanishes
at $0$ and $1$.

Let $h_n$ interpolate $h$ linearly between the points $k/n$, $k = 0, \dots, n$. Since $h$ is uniformly continuous,
$\|h_n - h\|_\infty \to 0$. For bounded $u$ and $v$, the expression inside \eqref{eq:defect} for $u$ and for $v$ differs by at most
$(1 + t + (1-t))\,\|u - v\|_\infty$, so $|\Def_t(u) - \Def_t(v)| \le 2\|u - v\|_\infty$, and likewise
$|\E(u) - \E(v)| \le \|u - v\|_\infty$. Hence $\Def_t(h_n) > 0$ for large $n$, and $\E(h_n)/\Def_t(h_n)$ tends to
$\E(f)/\Def_t(f)$.

Each $h_n$ is piecewise linear and vanishes at $0$ and $1$; let $L_n$ be its largest absolute slope. Pick
$\lambda_n > 0$ with $\lambda_n L_n < 1$ and set $g_n(x) = x + \lambda_n h_n(x)$. Then $g_n(0) = 0$, $g_n(1) = 1$,
and for $y > x$
\[
g_n(y) - g_n(x) \ge (1 - \lambda_n L_n)(y - x) > 0,
\]
so $g_n$ is strictly increasing and piecewise linear. The identity map is affine, so $\Def_t(g_n) = \lambda_n
\Def_t(h_n)$ and $\E(g_n) = \lambda_n \E(h_n)$, and $g_n$ has the ratio of $h_n$. Taking the supremum over $f$ gives
the claim.
\end{proof}

At $t = \tfrac13$ the supremum is attained. The 11-knot function $h$ of Section~\ref{sec:third} has largest absolute
slope $\tfrac{409}{5}$, so $g(x) = x + h(x)/100$ has least slope $1 - \tfrac{409}{500} = \tfrac{91}{500}$. Then
$\Def_{1/3}(g) = \tfrac1{100}$ and $\E(g) = \tfrac{3}{280}$, so $\E(g)/\Def_{1/3}(g) = \tfrac{15}{14} =
C_{\mathrm{cont}}(\tfrac13)$. The supplied script \texttt{p34\_routeT\_check\_t1-3\_11knot.py} checks these numbers
exactly.

\section{A finite grid bounds the defect}\label{app:grid}

\begin{proposition}\label{prop:grid}
Let $t \in (0,1)$ and let $f$ be $L$-Lipschitz on $[0,1]$, so $|f(x) - f(y)| \le L|x - y|$. Let $G \subseteq [0,1]$
be finite, with covering radius $\gamma = \max_{z \in [0,1]} \min_{u \in G} |z - u|$, and let $\Def_{t,G}(f)$ be the
largest absolute value of the expression inside \eqref{eq:defect} over $x, y \in G$. Then
\[
\Def_{t,G}(f) \le \Def_t(f) \le \Def_{t,G}(f) + 2L\gamma \qquad\text{and}\qquad \E(f) \le C_b(t)\,\bigl(\Def_{t,G}(f) + 2L\gamma\bigr).
\]
If $G$ contains $0$ and $1$ and its successive points are $\Delta$ apart, then $\gamma = \Delta/2$ and the allowance $2L\gamma$
equals $L\Delta$.
\end{proposition}

\begin{proof}
Write $R(x,y)$ for the expression inside \eqref{eq:defect}. The lower bound holds because $G \times G \subseteq
[0,1]^2$. For the upper bound take $x, y \in [0,1]$ and $u, v \in G$ with $|x - u| \le \gamma$ and $|y - v| \le \gamma$. Each
of the three terms of $R$ moves by at most $L$ times the move of its argument, so
\begin{align*}
|R(x,y) - R(u,v)| &\le L\,\bigl|t(x-u) + (1-t)(y-v)\bigr| + tL|x-u| + (1-t)L|y-v| \\
&\le 2L\bigl(t|x-u| + (1-t)|y-v|\bigr) \le 2L\gamma .
\end{align*}
Hence $|R(x,y)| \le \Def_{t,G}(f) + 2L\gamma$ for all $x$ and $y$. The bound on $\E(f)$ follows from the definition
\eqref{eq:constant} when $\Def_t(f) > 0$; when $\Def_t(f) = 0$, $f$ is affine by Proposition~\ref{prop:zero} and
$\E(f) = 0$. On a grid with spacing $\Delta$ that contains $0$ and $1$, every point lies within $\Delta/2$ of a grid
point, with equality at the midpoints of the cells.
\end{proof}

The factor $2$ comes from the proof and is not shown to be sharp. If $f$ has a modulus of continuity $\omega$ in place
of a Lipschitz bound, the same argument gives the allowance $2\omega(\gamma)$.
At the symmetric weight $t = \tfrac12$, the slope bound can be dropped if the grid is evenly spaced and the distance is
also measured on it.
On the grid $\{k/N\}$ with $N \ge 2$, Nefedov \cite{nefedov2026} bounds the distance from the grid values to the
nearest affine map by the largest miss over the grid pairs whose midpoint is again a grid point (Corollary~4 there).
On the dyadic grids $\{k/2^m\}$ the sharp factors are $\tfrac12$, $\tfrac56$ and then $1$ from $m = 3$ on
(Theorem~1 there). Proposition~\ref{prop:grid} holds at every weight and bounds the distance on the whole interval, but it
needs a slope bound or a modulus of continuity.

\section{Proof of the translation to loudness scales}\label{app:translation}

The statement is in Section~\ref{sec:applied}. For the proof, relabel each level
by its normalised loudness $v = (\psi(x) - \psi(a))/(\psi(b) - \psi(a))$. The relabelling is a bijection of $[a, b]$ onto $[0,1]$,
and it turns the match into the weighted mean $\eta v + (1 - \eta) w$. So $g$ becomes a bounded function on $[0,1]$
with defect $\delta(g)$ at weight $\eta$, and the affine maps of $v$ are exactly the maps $\alpha + \beta\psi$. The
definition \eqref{eq:constant} gives the bound. Pulling a near-extremal function back through the relabelling gives
sharpness.

\section*{Use of AI tools}
AI tools (Claude, ChatGPT and its Codex app, Gemini, Perplexity and Wolfram) helped the author draft technical passages, edit the language, write
verification code, search the literature and check the mathematics, and gave adversarial reviews. Some results first came from these tools. ChatGPT first produced the proofs of
Proposition~\ref{prop:interval} and Theorem~\ref{thm:strict}, and Claude checked them line by line. Claude first
produced the continuous extremal function at weight $\tfrac25$ in Appendix~\ref{app:ramp}, and ChatGPT the second route
in the Remark of Section~\ref{sec:twofifths}. ChatGPT first produced the 11-knot function of Section~\ref{sec:third}
and Propositions~\ref{prop:increasing} and~\ref{prop:grid}, and Claude rechecked all three. Claude computed the values in Section~\ref{sec:family} and the simulation
in Section~\ref{sec:applied}. Separately written verification code confirmed the extremal function, the second route and each computed value. The author directed this
work and checked and revised all text and code. No AI tool is an author.

\bigskip
\noindent\begin{minipage}{\linewidth}
\begin{verse}
\emph{Though weighted means are a little away,}\\
\emph{A line remains not far astray.}\\
\emph{Where balance reigns, the bounds are tight,}\\
\emph{And hidden cycles set the height.}
\end{verse}
\end{minipage}

\end{document}